\documentclass{article}
\usepackage{arxiv}

\usepackage{fontspec}
\usepackage[american]{babel}
\usepackage{booktabs}
\usepackage{array}
\usepackage{amsmath}
\usepackage{unicode-math}
\usepackage{graphicx}
\usepackage{xcolor}
\definecolor{keyink}{HTML}{514360}
\newcommand{\keyvalue}[1]{\textcolor{keyink}{\textbf{#1}}}
\usepackage[expansion=false]{microtype}
\usepackage{placeins}
\usepackage{caption}
\newcommand{\panelletters}{}
\DeclareCaptionLabelFormat{panelrange}{#1~#2\panelletters}
\usepackage{natbib}
\usepackage[hidelinks]{hyperref}
\usepackage{url}
\usepackage{doi}

\title{Continued Participation and Repeat Contact\\Diverge by Forum Size}
\author{Pengjia Cui\\[2pt]\normalfont Computational Social Science, University of California San Diego, La Jolla, CA, USA\\[2pt]\normalfont\small \href{mailto:pcui@ucsd.edu}{pcui@ucsd.edu}\quad\textbar\quad\href{https://orcid.org/0009-0004-6360-8897}{ORCID 0009-0004-6360-8897}}
\date{}
\renewcommand{\shorttitle}{Continued Participation and Repeat Contact by Forum Size}
\hypersetup{pdftitle={Continued Participation and Repeat Contact Diverge by Forum Size},pdfauthor={Pengjia Cui},pdfsubject={Participation and repeat contact in public reply networks},pdfkeywords={online communities, repeat contact, community size, reply networks, interpersonal communication}}

\begin{document}
\raggedbottom
\maketitle\vspace{-24pt}

\begin{abstract}
A forum can keep a contributor while a member stops hearing from that person. We traced 211,411 encounters across 1,702 online forums on one platform in 2014. Only accounts with at least 50 comments sitewide that year were visible. Over four weeks, each member sent a reply and heard from just one person. In the next four, that person sent no visible replies in the forum and someone outside the pair's recent circle answered the member. We followed one such responder per encounter, averaging over equally likely choices. We standardized 209,993 encounters by date, member activity and the widest reach among each member's outside responders. In the following four weeks, the selected responder answered others in 45.04\% of cases in the smallest forums and 49.16\% in the largest. Among those who did, 2.50\% and 0.28\%, respectively, also answered the member. Two forum-wide reallocations using later contact counts reproduced 66\% and 74\% of this 2.22-percentage-point gap. When someone else also answered the member, 4.71\% and 0.53\% of continuing responders replied to that member again. In a separate comparison, balancing responders' prior activity and reach sharply narrowed the large-forum advantage in continued participation and slightly widened the small-forum advantage in repeat contact.
\end{abstract}

\keywords{online communities \and repeat contact \and community size \and reply networks \and interpersonal communication}

\section{When people stay and partners change}

In one large forum, 139,947 accounts sent replies over four weeks. Of those writers, 55,440 wrote again in the next four. How many answered even one of the same people? Just 299 (Figure~\ref{fig:atlas}\textbf{a}).

What does a forum retain when its writers stay? Communities depend on continuing contributions \citep{butler2001}. In their second study, \citet{panek2018} found less turnover among active commenters in larger groups. Personal networks can retain their size while the people in them change \citep{small2015}. \citet{choi2018} traced such turnover among discussion partners in a South Korean political forum.

Suppose a writer answers two members and later answers just one of them again. A single reply tells us something about both members. It renews contact with one. It also shows that the writer missing from the other member's list is still answering people in the forum.

\begin{figure}[!t]
\centering
\def\panelletters{a}
\includegraphics[width=\linewidth]{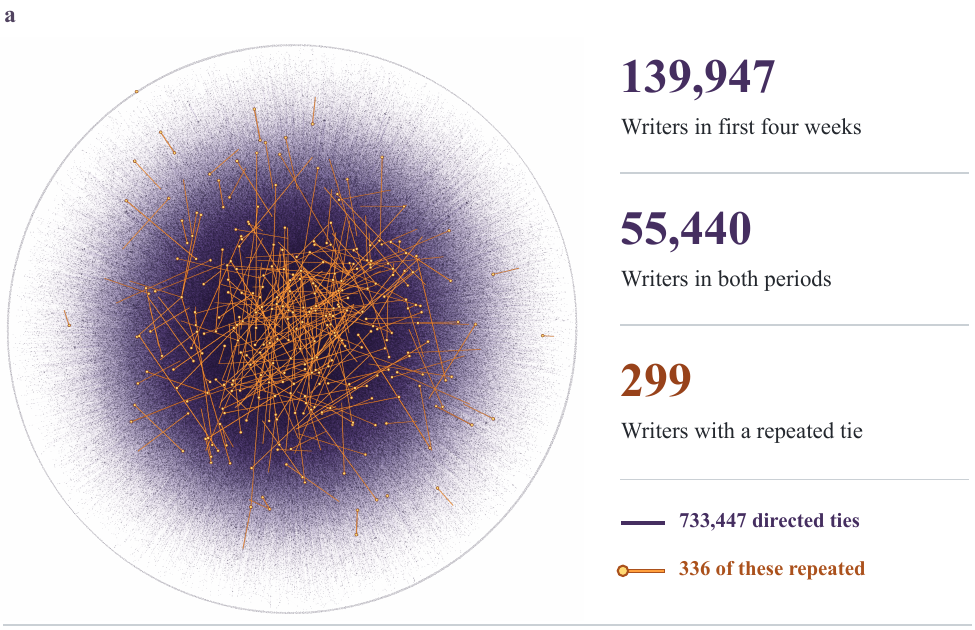}
\caption{\textbf{Who wrote again, and to whom?} We chose the largest of 5,133 baselines by account count. The map covers 243,818 senders and recipients in the two four-week periods that followed. Gold lines mark 336 ties repeated in the same direction. Gold dots mark their 299 writers (0.54\% of those writing both times), including 52 who answered only past recipients. The outer ring consists mainly of small disconnected components. Opposite directions can overlap. Arrowheads are omitted.}
\label{fig:atlas}
\end{figure}

A reply to any former recipient put a writer among the 299. For a member, it matters which recipient. Consider someone whose only responder falls silent. A writer outside the pair's recent circle now replies. If this new writer goes on answering other people, will the member hear from that writer again?

We choose one outside writer before looking ahead, giving each outside responder an equal chance. Members of the largest forums more often met a writer who went on to answer others. Given that activity, members of the smallest forums were nearly nine times as likely to hear from that writer again. Even there the chance was only one in forty.

A writer could be the only person who replied to the member at all. What if we require a reply from someone else too? At both extremes of forum size, the writer answered others and the member heard from someone else in about one encounter in five. The writer also replied to the member in about one such case in 21 in the smallest forums and one in 187 in the largest.

\section{Whose participation sustains a particular contact?}

\subsection{One contribution in several members' histories}

Three members each heard from just one person in four weeks. Each had a different responder. In the next four weeks those responders fell silent and one writer, B, answered all three members. Over the following four weeks one heard from nobody. The other two heard from five people each. Only one heard from B again (Figure~\ref{fig:paths}\textbf{b}).

\begin{figure}[t]
\ContinuedFloat
\centering
\def\panelletters{b}
\includegraphics[width=\linewidth]{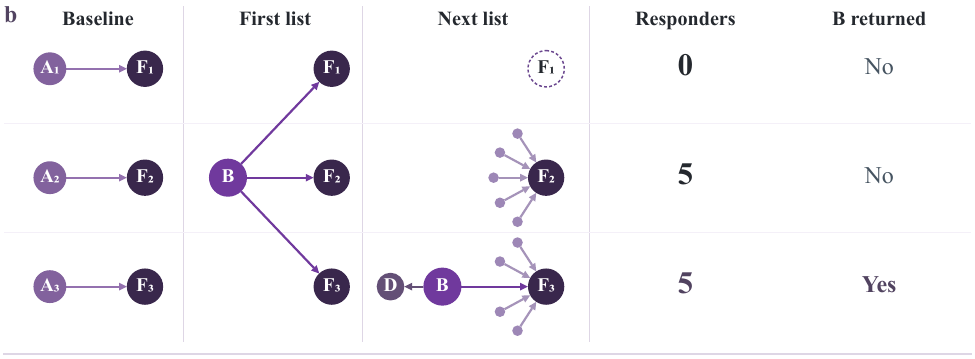}
\caption{\textbf{One responder, three recipients.} In this separate example each period lasts four weeks. Arrows show all 16 direct ties into the three members plus one from B to D. The last two columns summarize the next list. The dashed circle marks a member who neither sent nor received replies then. We selected the case for its three outcomes. Before further restrictions, 259 of 34,287 eligible writer observations showed all three.}
\label{fig:paths}
\end{figure}

A public reply has a direct addressee and a potential audience of other readers \citep{osullivan2018}. B's reply to a fourth person, D, records B's continued participation in all three members' histories. Only D is its direct addressee.

Which members meet a writer who stays? Even if the same proportion stay in two forums, the answer depends on whom they address. Answering ten members gives a writer ten chances to appear in a sample of reply ties \citep{alipourfard2020}. Sampling members first gives writers more weight on shorter lists \citep{evtushenko2023}.

Prior contacts can shape those lists \citep{feld1981,kossinets2009,romero2010}. Visible mutual contacts encouraged follow-backs in a field experiment \citep{closurefield2025}. Public discussion also admits outsiders \citep{shugars2025}. As in diffusion \citep{bakshy2012}, individually unlikely sources can predominate.

Some contributors routinely answer many people \citep{himelboim2008,welser2007}. A small share of a busy writer's replies may still give a member a better chance of hearing back than a large share of an occasional writer's replies.

Suppose members of larger forums more often encounter wide-ranging writers and these writers more often keep participating. Within a size group, compare members with similar activity at the same date. Among writers who continue, are those who initially answered many people less likely to return to a particular member than those who answered few? If so, the mix of writers could help explain both size gaps. If they are more likely to return, their greater presence in large forums could mask part of the small-forum advantage in repeat contact.

\subsection{Who gets another reply, and from whom?}

Receiving a reply to a first post predicted further participation by newcomers \citep{joyce2006}. In a study of online forums, deeper discussions correlated with language signaling stability and sociability \citep{mcewan2016}. A forum offers many potential sources of another reply.

If a small-forum advantage in repeat contact simply reflects a greater chance of hearing from anyone, former responders should appear on similar shares of nonempty lists across sizes. Yet a reply from the former responder alone makes a list nonempty. A third person's reply establishes that the member has another source of replies whether or not the former responder returns.

Longer lists offer more chances to find a particular writer. A gap due to list length should shrink at equal lengths. Familiar partners may attract more replies \citep{iniguez2023}, though communication patterns can outlast particular partners \citep{saramaki2014}. We ask how much initial two-way contact contributes to the gap.

Answering ten people reaches a larger share of a hundred than of a thousand. If this accounts for much of the gap, reallocating replies within forums at given contact counts should reproduce it. Smaller gatherings \citep{ren2007} and shared interests \citep{hwang2021} may also bring people together again.

We ask how many returns occur above that expectation per hundred encounters with continuing writers, and how often partners return relative to it. A rare return can stand out against a low expectation.

\subsection{The place of one reply in two personal networks}

Contributions can circulate through a group or pass back and forth within a pair \citep{faraj2011}. Imagine a member who once heard from several people and now hears from just one. This exchange could look exclusive from the member's side even if the writer answered dozens of people in the same period.

A writer with many addressees has many chances to fill that one place. Two comparisons follow. How often does an earlier writer fill it while also answering others? When an earlier writer does fill it, how often is that person still answering others? Each question gives a different meaning to the same reply.

\section{Following recipients and responders}

\subsection{Three periods in the same forum}

The Stanford Network Analysis Project's Reddit networks \citep{snapreddit,hamilton2017} cover 2,046 subreddits in eleven four-week periods from January 27 through November 30, 2014. The publishers required at least 100 comments every week and excluded two atypical forums. Only accounts with at least 50 Reddit comments that year appear. Later activity can thus influence who appears on a first list or looks like someone's sole responder.

Each link in the reply files runs from the account replying to the account it answered. We exclude self-replies and count each ordered pair once per period. Two development samples stratified by file size covered 335 forums. The remaining 1,711 had also contributed to earlier network analyses.

We chose three baselines during development, beginning March 24, June 16 and September 8. At each, we identified members F who sent a reply and heard from exactly one account, A. In the next four weeks, A sent no visible replies there on 1,080,331 of 2,463,003 occasions. These pauses involved 613,339 recipients and made changes of source easy to identify. We also compare episodes in which A replied to others.

Unlike studies of re-entry to a thread \citep{zeng2019}, we pool replies within a forum. A repeat can occur in another discussion or extend a conversation across a window boundary. It can be unwelcome \citep{kumar2023}. We cannot recover independent posts, reading or event times.

An \emph{outside responder}, B, answered F during A's pause. In this forum B had exchanged no direct replies with F in either direction in the preceding eight weeks or with A in the four-week baseline. Older ties are possible. We observe A's pause and B's reply in the same window.

We ranked the three starts in each of the 1,711 study forums by baseline account count. The largest baseline had 159,715 accounts. Figure~\ref{fig:atlas}\textbf{a} combines 733,447 distinct directed ties from the next two periods in one Gephi ForceAtlas2 layout \citep{jacomy2014}. Darker areas contain overlapping ties. Gold lines show repeats, gold dots their writers. Other nodes scale with degree. A writer who repeats several ties counts once.
\par In Figure~\ref{fig:paths}\textbf{b} we started with writers who answered multiple eligible members and later reached at least two people. The three members, their original responders, B and the additional addressee D had to be distinct. We favored B alone on the first lists and two equally long later lists.

\subsection{One responder per encounter}

We call the people who answered F during A's pause the \emph{first list}, $S_1$. In Figure~\ref{fig:paths}\textbf{b} this is the middle period. The \emph{next list}, $S_2$, covers the following four weeks and can be empty. Write $O$ for the outside responders in $S_1$. Of 212,515 pauses with a reply, 211,411 involved outsiders (99.48\% of those with a reply and 19.57\% of all pauses). These encounters covered 157,404 recipients in 1,702 forums (Table~\ref{tab:entry}).

We choose B uniformly from $O$ before looking at $S_2$. In the next four weeks B \emph{continues} if B answers anyone besides F and \emph{returns} if B replies to F again. B can do both. B need not have answered others earlier. Answering F alone counts as a return and as writing, but leaves B outside the group answering others.

Each encounter starts with one unit divided equally among the $|O|$ eligible names. An outsider alongside three insiders gets the full unit. With four outsiders, one who answers others later contributes a quarter to the continuing denominator and that same quarter to the numerator if also answering F. We sum before dividing. Recipients and writers can recur.

Across all sizes, B answered both F and others in 0.33\% of initial choices. The return rate when B answered others was 0.620\%. Giving each tie a full unit favors long lists and raises this rate to 0.915\% (Appendix~\ref{app:entry}).

\subsection{Comparing forum sizes}

Forum size counts all distinct baseline accounts, including those only receiving replies or visible solely through self-replies. Development-sample quartiles define groups I--IV ($\leq416$, 417--730, 731--1,680 and $>1{,}680$ accounts). Of 1,711 forums, 513 changed groups but just one appeared at both extremes.

Table~\ref{tab:person} compares members with similar activity in the four weeks when B answered F. We align the date, F's numbers of senders and addressees, and the largest number of others any outside responder answered. This \emph{list maximum} captures whether F met a wide-ranging writer. We group counts as 0, 1, 2--3, 4--7 and at least 8.
If one writer answered F alone and another answered twenty others, both share a maximum of twenty and keep equal shares.

Figure~\ref{fig:composition}\textbf{b} starts again with date and F's activity alone. We then balance the selected writer's baseline status (absent, visible without sending, or sending) and breadth at contact (other addressees in the same bands). Writers on the same list can now carry different weights.

We give more weight to combinations well represented in all four groups (Appendix~\ref{app:entry}). Table~\ref{tab:person} retains 221 of 288 strata, 209,993 lists and 2,585 of 2,597 lists with outside returns. We standardize before dividing joint by conditioning probabilities. Pointwise 95\% intervals use 2,000 whole-forum resamples, rebuilding support and weights with all starts kept together. All comparisons are exploratory.

\subsection{Opportunities to meet again}

Given later contact counts, how often would F hear from B under forum-wide mixing? For each observed list length we draw \emph{distinct senders} from everyone except F who replied in that forum and period. We weight a single name by the writer's number of addressees and longer lists by the product of those counts.

We also swap the targets of pairs of ties, preserving every account's incoming and outgoing partner counts jointly \citep{fosdick2018,hobson2021}. Both allocations update who answers others. A writer with one addressee leaves that group if assigned to F. A writer with at least two always qualifies.

Both allow replies across discussions and use later counts that include actual returns. We also constrain the mix of responders by prior visibility and contacts shared with F (Appendix~\ref{app:opportunities}).

\FloatBarrier
\section{Where do earlier responders go?}

\subsection{One writer and several former recipients}

In the opening forum, 55,141 of the 55,440 writers active in both periods addressed only different people later. Of the 299 who returned to an earlier recipient, 52 replied only to earlier recipients and 247 also answered someone new to their list. If a writer had several earlier recipients, which of them heard from that writer again?

We turn from that single forum to the outside responders in all eligible encounters. Counting each B once per forum and start gave 558,352 observations. In 46,938, B answered at least two eligible members. In 34,002 of these, B later addressed enough people to reach every one of those members.
\begin{figure}[!htbp]
\ContinuedFloat
\centering
\def\panelletters{c--d}
\includegraphics[width=.48718\linewidth]{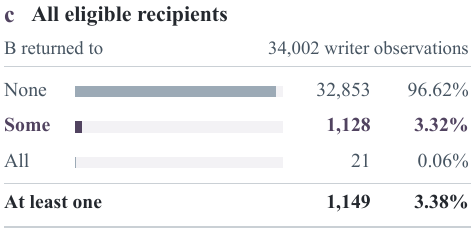}\hfill\includegraphics[width=.48718\linewidth]{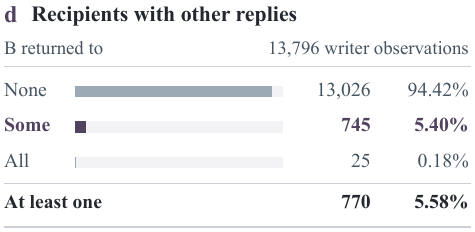}
\caption{\textbf{Which recipients heard from B again?} Each writer counts once per forum and start. Of the 34,287 observations eligible before case selection in \textbf{b}, panel \textbf{c} excludes 285 with too few later addressees to reach every eligible recipient. Panel \textbf{d} keeps writers with at least two recipients who heard from others and counts returns to that subset. Percentages are unadjusted.}
\label{fig:sharedwriters}
\end{figure}

B returned to an earlier recipient in just 1,149 of these 34,002 cases. In 1,128 B reached some and in 21 all. Perhaps the other recipients had dropped out of the exchange. We therefore counted only recipients who also heard from someone else. Of 770 writers who returned to someone in this smaller set, 745 reached just a subset (Figure~\ref{fig:sharedwriters}\textbf{c--d}).

The three members in the example make the difference easy to see. Yet most writers appeared on just one eligible list per forum and start. These writers accounted for most of the return gap reported below (1.629 of 2.217 percentage points, Appendix~\ref{app:writerchecks}).

\subsection{The member's next list of responders}

Why do so many lists include outsiders? Among similarly active candidates who wrote at baseline, a contact of A was more likely than an outsider to answer F. Yet A's contacts made up just 0.030\% of all eligible pairings with baseline senders and supplied 0.96\% of the resulting ties. Writers who had sent no replies at baseline supplied 45.64\% of all outside ties (Appendix~\ref{app:entry}).

Outsiders were the only responders on 97.27\% of occasions with a reply during A's pause. Of 211,411 encounters with an outsider, F heard back in the following four weeks in 88,511 (72,791 recipients). Every name changed in 85,692 of these (96.82\% [96.29, 97.28], Table~\ref{tab:paths}).

Even when someone returned, a new name usually appeared too (2,468 of 2,819 lists). That person could be A, back after the pause.

Where did the missing writers go? Even when every name changed, a writer selected uniformly from the full first list was answering others in 56.51\% of encounters [54.50, 58.36]. Searching the list for \emph{any} such person raised the figure to 76.69\% (65,719 lists). Among outsiders the rates were 56.32\% and 76.45\% (Table~\ref{tab:turnoverpeople}).

\begin{table}[htbp]
\centering
\caption{Who replied to F after an outside responder appeared?}
\label{tab:paths}
\small
\renewcommand{\arraystretch}{1.15}
\begin{tabular*}{.96\linewidth}{@{\extracolsep{\fill}}lrrrrr@{}}
\toprule
Baseline accounts & No reply & All different & Previous only & Both & Total\\
\midrule
$\leq416$ & 7,324 & 4,734 & 56 & 399 & 12,513\\
417--730 & 8,995 & 5,713 & 51 & 358 & 15,117\\
731--1,680 & 17,076 & 11,644 & 88 & 590 & 29,398\\
$>1{,}680$ & 89,505 & 63,601 & 156 & 1,121 & 154,383\\
\midrule
All sizes & 122,900 & 85,692 & 351 & 2,468 & 211,411\\
\bottomrule
\end{tabular*}
\par\smallskip
\parbox{.96\linewidth}{\small\emph{Note.} Each observation follows one recipient in one forum from one start. Previous means anyone on the first list. Both means a previous responder and someone absent from that list. The four outcomes are mutually exclusive.}
\end{table}

On 30,024 completely replaced lists with just one initial name, choosing one writer and looking for any continuing writer gave the same rate (53.91\%). With several names the rates were 57.91\% and 88.98\%. Each additional name gave F another chance to have met someone who kept writing.
\par The share with any former responder still active was about 77\% whether we drew reply ties or distinct senders. The draws hold fixed who kept writing. With so few returns, excluding them changes that share very little (Appendix~\ref{app:opportunities}).
\par Even when all the incoming names changed, F sometimes replied to a previous responder (719 cases, 0.84\% [0.70, 1.01]). Among the previous responders F answered, all had one-way ties to F in 250 cases and all had exchanged replies both ways in 458. The other 11 involved both histories.

\FloatBarrier
\subsection{Two routes to a further reply}

Who entered this comparison? A paused more often in I than in IV (52.82\% versus 42.07\%). During pauses F heard from outsiders slightly less often in I (18.67\% versus 19.81\%). Together these conditions selected 9.86\% and 8.34\% of eligible baselines (Table~\ref{tab:entry}).

\begin{figure}[t]
\centering
\def\panelletters{}
\includegraphics[width=\linewidth]{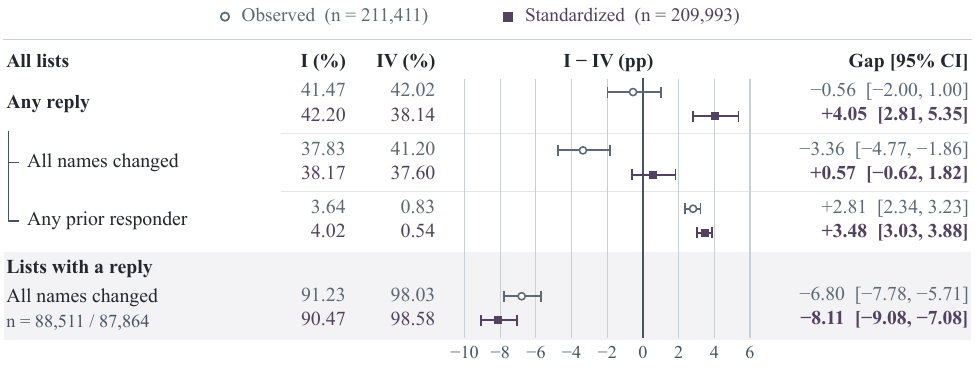}
\caption{\textbf{Who answered the member?} The indented rows split replies by whether a previous responder returned. Shading restricts the denominator to lists with a reply. Circles show unadjusted differences and squares show standardized differences, in percentage points (pp) for the smallest minus the largest group. Whiskers give 95\% intervals from 2,000 forum draws.}
\label{fig:conditions}
\end{figure}

Before adjustment, members in I and IV heard back about equally often (41.47\% versus 42.02\%). Replies solely from different people favored IV by 3.36 points. Replies involving a previous responder favored I by 2.81. Among similar initial encounters, 42.20\% in I and 38.14\% in IV heard back (gap 4.05 points [2.81, 5.35]). Previous responders accounted for 3.48 points [3.03, 3.88] of that gap and entirely different responders for 0.57 [$-0.62$, 1.82] (Figure~\ref{fig:conditions}).

Most of the shift for different responders occurred when we aligned the date and F's activity. On shared support, the gap for replies exclusively from different people went from $-3.41$ to $+0.03$ points at this step, then to $+0.57$ with the list maximum.

Among members who heard back, 90.47\% in I and 98.58\% in IV heard only from different people (gap $-8.11$ points [$-9.08$, $-7.08$]). A was among the new names in 94 of the 85,692 complete turnovers.

Did B return in Figure~\ref{fig:paths}\textbf{b}? B did answer an earlier recipient again. From the members' side, one list was empty, one changed completely and one included B and four others.

Even finding a familiar name leaves a question open. Suppose two writers answered F and one came back. The list records a return whichever writer it was. We therefore follow one particular outside writer chosen before looking ahead. We can trace where that writer went even if F received no further reply.
\FloatBarrier

\section{When a contributor stays, who hears from that person?}

\subsection{Continuing to write and returning to the same member}

Who kept writing? Before adjustment, B answered others in 42.97\% of choices in I and 55.82\% in IV. After adjustment the first three groups differed by less than one point. Members of the largest forums still had the highest chance of encountering a writer who continued (Table~\ref{tab:person}).
\par Who heard from that writer again? Among choices in which B continued, the chance of a reply to F fell at each step, from 2.50\% in I to 0.28\% in IV (gap 2.217 points [1.848, 2.598]). Including writers who came back solely to answer F among both senders and returners gave 2.76\% and 0.34\%.
\par Even a writer who initially answered F alone could go on to reach others. B answered only F at first contact in 26.33\% of choices in I and 25.97\% in IV. In 17.89\% and 20.18\% of these choices, respectively, B went on to answer others (Appendix~\ref{app:persistence}).

\begin{table}[t]
\centering
\caption{What happened to the selected responder and the original recipient in the next four weeks?}
\label{tab:person}
\small
\setlength{\tabcolsep}{2.35pt}
\renewcommand{\arraystretch}{1.23}
\begin{tabular*}{\linewidth}{@{\extracolsep{\fill}}lrrrrrrr@{}}
\toprule
& \multicolumn{2}{c}{Unadjusted (\%)} & \multicolumn{4}{c}{Standardized (\%)} & Standardized gap\\
\cmidrule(lr){2-3}\cmidrule(lr){4-7}
Outcome & I & IV & I & II & III & IV & I minus IV [95\% CI]\\
\midrule
\multicolumn{8}{@{}l}{\emph{All initial choices}}\\[1pt]
B answered others & 42.966 & 55.824 & 45.044 & 45.423 & 45.667 & 49.163 & $-4.119$ [$-5.988$, $-1.914$]\\
\quad B answered others, F heard back & 19.483 & 24.832 & 20.674 & 20.176 & 20.026 & 20.149 & 0.525 [$-0.636$, 1.785]\\
\quad B answered others and F & 1.022 & 0.187 & 1.125 & 0.720 & 0.501 & 0.138 & 0.987 [0.813, 1.170]\\
F was B's only addressee & 0.124 & 0.023 & 0.121 & 0.066 & 0.061 & 0.026 & 0.095 [0.050, 0.139]\\
Any reply from B to F & 1.146 & 0.210 & 1.246 & 0.786 & 0.562 & 0.165 & 1.081 [0.901, 1.267]\\
\addlinespace[6pt]
\multicolumn{8}{@{}l}{\emph{When the chosen responder answered others}}\\[1pt]
F heard back & 45.345 & 44.482 & 45.897 & 44.419 & 43.852 & 40.984 & 4.913 [3.340, 6.425]\\
B returned if F heard back & 5.244 & 0.753 & 5.442 & 3.568 & 2.503 & 0.686 & 4.756 [3.963, 5.564]\\
\keyvalue{B returned} & 2.378 & 0.335 & \keyvalue{2.498} & 1.585 & 1.098 & \keyvalue{0.281} & \keyvalue{2.217} [1.848, 2.598]\\
\addlinespace[6pt]
\multicolumn{8}{@{}l}{\emph{Including responders who replied only to F}}\\[1pt]
B sent a reply, all choices & 43.091 & 55.846 & 45.165 & 45.489 & 45.729 & 49.189 & $-4.024$ [$-5.890$, $-1.800$]\\
B returned, all senders & 2.660 & 0.375 & 2.759 & 1.728 & 1.230 & 0.335 & 2.424 [2.042, 2.809]\\
\bottomrule
\end{tabular*}
\par\smallskip
\parbox{.99\linewidth}{\small\emph{Note.} The unit is a recipient in one forum at one start. Each of 211,411 lists starts with one unit divided among its outside responders. Groups I--IV span $\leq416$, 417--730, 731--1,680 and $>1{,}680$ accounts. Standardization aligns date, F's activity and the list maximum on 209,993 lists (607,102 ties, 341,153 with B answering others). Indented rows use all choices. Hearing back includes a reply from B alone. The last row includes writers answering only F in both totals. Gaps use unrounded rates in percentage points.}
\end{table}

Where did the extra activity in IV appear? Per hundred initial choices, IV had 4.644 more in which B answered others and F went unanswered. Cases in which F was still writing accounted for 2.223 points. The separate rates of B answering others and F going unanswered reproduced nearly the entire difference under independence within strata (Appendix~\ref{app:sensitivity}).

Ten forums carried 31.56\% of the initial weight in IV. Without them, IV's lead in continuation fell from 4.119 to 2.851 points. I's lead in return among continuing choices shifted less, from 2.217 to 2.132.

The pattern also appeared when A kept answering others. Comparing similar encounters across both settings and all four sizes gave return gaps of 2.348 points when A paused and 2.522 when A continued (difference $-0.174$ [$-0.672$, 0.325]). With finer balancing of baseline activity, the pause group's return gap remained, but the interval for its continuation gap included zero. This comparison retained much less of the original sample (Tables~\ref{tab:pausesize} and~\ref{tab:coverage}).

Now follow 10,000 standardized choices in each group. B answered others in about 4,504 choices in I and 4,916 in IV. F also heard back in 2,067 and 2,015 of these (I minus IV, 0.525 points [$-0.636$, 1.785]). How often did the writer who continued personally reply to F? About 113 times in I and 14 in IV (Figure~\ref{fig:selected}\textbf{a}).

At both ends of the size range, B answered others and F received a reply in about one encounter in five. What differed was how often a reply linked the two. The extra activity in IV offset little of the difference in repeat contact (Appendix~\ref{app:opportunities}).
\FloatBarrier
\subsection{What if someone else answers the member?}

Set aside B's reply in Figure~\ref{fig:paths}\textbf{b}. The two members with five responders still heard from other people. B still answered D. We can use those other replies to establish that B was writing and F was receiving replies, then ask whether B also answered F.

\begin{figure}[t]
\centering
\def\panelletters{a}
\includegraphics[width=\linewidth]{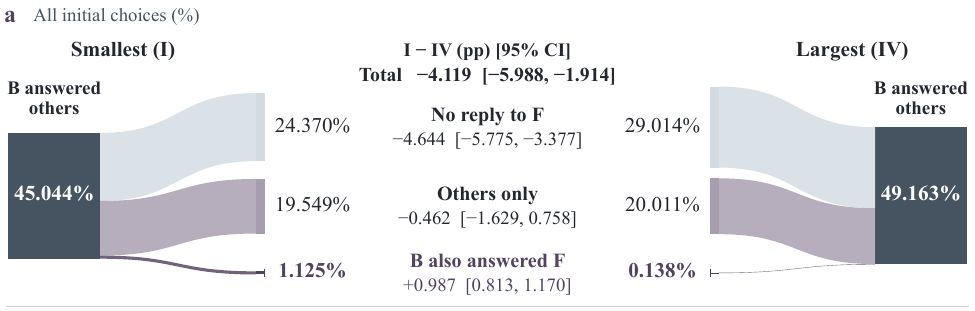}
\caption{\textbf{Whom did F hear from when B answered others?} Ribbons use all standardized choices. Dividing each bottom share by its dark block gives the return rate among those answering others, 2.50\% in I and 0.28\% in IV. Ticks mark the thinnest ribbons. Gaps are in percentage points with 95\% intervals.}
\label{fig:selected}
\end{figure}

Among the choices in Table~\ref{tab:person} where B answered others and F heard back, B replied to F in 5.442\% of cases in I and 0.686\% in IV. These rates include cases in which B was F's only responder. Requiring another source of replies removes 261 such ties across all four groups from both the numerator and the denominator (Appendix~\ref{app:opportunities}).
\par B answered others and F heard from someone besides B in 20.514\% of initial choices in I and 20.118\% in IV (gap 0.396 points [$-0.760$, 1.646]). Of 10,000 standardized choices, about 2,051 and 2,012 remain. B answered F in about 97 and 11 of them. Using unrounded weights gives 4.707\% versus 0.534\% (gap 4.173 points [3.451, 4.923], 2.737 expected under distinct draws). When F also had to answer somebody besides B the rates were 5.014\% and 0.573\% (Appendix~\ref{app:history}). Each restriction selects different encounters.

\par How much of the original 2.217-point gap arose simply because members in small forums heard back more often? Among all choices in which B answered others, receipt accounted for 0.151 points. The other 2.066 points came from \emph{who} answered once a member heard back (Table~\ref{tab:lengthB}).

Longer lists offer more chances to find B. Yet among continuing choices where F heard back, 12.09\% in IV and 8.34\% in I involved at least eight responders. The mix of lengths contributed $-0.105$ points to the return gap. B appeared more often in I in every length band. These within-band differences contributed 2.171 points (Table~\ref{tab:lengthB}).
\par Comparing identical lengths gave the same direction. The 28 shared lengths excluded 650 of 3,164 repeat ties but retained 99.09\% and 95.81\% of repeat weight in I and IV. Aligning exact lengths raised the gap given receipt from 4.735 to 4.945 points [4.108, 5.727].
\par When a continuing B returned, F replied to B during the initial encounter or the next four weeks in 76.74\% of cases in I and 72.13\% in IV. Such exchanges contributed 1.714 [1.405, 2.033] of 2.217 points. Yet the initial mix of one-way and two-way contact accounted for little of the gap. Initial two-way shares among continuing choices (51.34\% versus 39.23\%) contributed just 0.031 points. Even after one-way contact, 2.31\% versus 0.22\% returned. Order within windows is unknown (Appendix~\ref{app:people}).

\subsection{Whom could a continuing writer reach?}

B needed at least two addressees to answer both F and others. This was possible in 75.25\% of continuing choices in I and 76.01\% in IV. Of these, 3.319\% and 0.370\% included F (gap 2.950 [2.461, 3.449]).

A writer answering ten people can reach a greater share of a small forum than of a large one. How much of the gap could this difference in opportunity reproduce?

Drawing distinct senders reproduced 1.456 of the 2.217 points separating I and IV (66\% [57, 77]), leaving 0.761 [0.419, 1.117]. Preserving all degrees reproduced 1.646 points (74\% [64, 88]), leaving 0.571 [0.236, 0.933] at fixed simulation means (Table~\ref{tab:persondetail}). These counts include actual returns. Both allocations allow replies across discussions, even between people who may never have been present together.
\par The distinct-sender draw also put most of the gap in \emph{who} answered once F heard back (1.366 of 1.456 points). Within list-length bands, differences in B's presence contributed 2.171 points in the data and 1.446 under the draw, leaving 0.725 [0.391, 1.059] (Table~\ref{tab:lengthB}).
\par Under distinct draws, expected rates differed sixteenfold (1.552\% in I and 0.096\% in IV), actual rates ninefold. Members in I saw more returns above expectation per hundred continuing choices (0.946 versus 0.185). A return in IV stood out more relative to the much lower local expectation (2.93 versus 1.61 times expectation).
\par Shared acquaintances might narrow the pool. Fixing counts of later senders by visibility and shared contacts at baseline gave expectations of 1.628\% and 0.101\%. Adding shared contacts after visibility moved the expected gap by 0.017 points [$-0.020$, 0.059]. It mattered more where another writer could replace B in the same category. A return can itself create the place to be filled (Table~\ref{tab:sharedcontact}).

Shared contacts can also form during the very period when B first answers F. Swaps preserving degrees, visibility and counts by shared contact during that period left 0.494 points [0.180, 0.806] above expectation at fixed simulation means. Participants may still concentrate in the same discussions, write at the same times or actively seek one another out.
\subsection{Do both gaps narrow when members meet similar writers?}

Imagine two members with four outside responders each. For one, all four writers answered twenty other people. For the other, only one did, and the remaining three answered this member alone. Both lists have the same length and maximum reach. One member is certain to draw a wide-ranging writer. The other has one chance in four.

Table~\ref{tab:person} balances the widest reach on each list. Figure~\ref{fig:composition}\textbf{b} starts a separate comparison. Its first row balances only date and F's activity. We hold this mix fixed across 209,788 lists, allowing members within a band to change weight. The 605,335 ties retain 99.74\% of the initial weight in Table~\ref{tab:person}. We keep original shares on 1,373 partial lists. Page~\pageref{app:fine} shows what happens if we simply replace the list maximum with B's reach.

\begin{figure}[!htbp]
\ContinuedFloat
\centering
\def\panelletters{b}
\includegraphics[width=\linewidth]{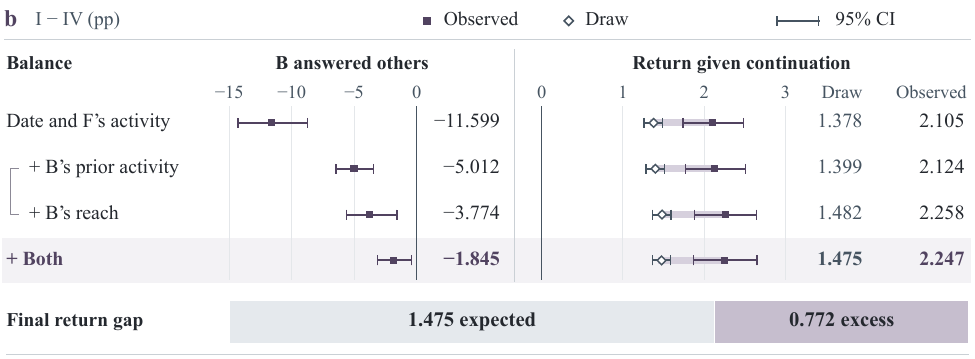}
\caption{\textbf{What changes when members meet similar writers?} All rows use the same 605,335 ties. Balancing date and F's activity alone, without the list maximum, gives IV an initial lead of 11.599 points. The middle rows add one writer feature each. The last adds both. The distinct-sender draw updates who qualifies as continuing. The bar shows the final return gap.}
\label{fig:composition}
\end{figure}

Balancing both writer characteristics narrowed IV's participation lead by 9.754 points [7.876, 11.578], from 11.599 to 1.845. I's lead in conditional return grew from 2.105 to 2.247 points, a change of 0.142 [0.080, 0.221]. Balancing after requiring continuation gave 2.244 [1.890, 2.666] across 631 strata.
\par History and reach went together. Under Table~\ref{tab:person}'s weights, 41.42\% and 48.31\% of choices in I and IV involved writers active at baseline. Among those reaching at least eight others at contact the shares were 75.73\% and 80.08\%. Adding reach alone narrowed IV's participation lead by 7.825 points. After prior activity it narrowed the lead by 3.168 [2.424, 3.872] (Table~\ref{tab:initialbreadth}), and by 1.652 [1.122, 2.107] with finer histories (p.~\pageref{app:fine}).

In Figure~\ref{fig:composition}\textbf{b}, once both features were balanced, the draw reproduced 1.475 of 2.247 points. The excess was 0.772 [0.427, 1.137]. Its change from the first row was uncertain (0.046 [$-0.007$, 0.108]).

For the same 3,415 writers who answered others in both I and IV, returns averaged 2.75\% and 0.49\%, weighting each writer equally. The people they answered could differ between forums (Appendix~\ref{app:writerchecks}).

\subsection{Did wide-ranging responders return less often?}

A writer may spread replies across many people. Does a member who encounters such a writer have a lower absolute chance of hearing from that person again?

We compared members who met a writer initially answering them alone with those who met one answering at least eight others. With date and F's activity aligned, the widest group accounted for 19.70\% of choices in I and 35.40\% in IV. We then balanced five levels of reach on 607,102 ties. Prior activity and later reach could vary.

Members were more likely to hear again from wide-ranging responders in all four settings. In I and IV, B continued in about 83\% of choices from the widest group. Among continuing choices, return rates for wide versus narrow reach were 4.00\% versus 0.69\% in I and 0.48\% versus 0.08\% in IV. Including those who wrote only to F narrowed each difference.

Those writers also answered more people later. In I, the widest group reached at least two people in 93.00\% of continuing choices and the narrowest in 41.41\%. After aligning recipient profiles, we still found higher return rates for wide-ranging writers in all four settings. With each group's own mix of recipients, both groups returned more often than their contact counts predicted. The ratio of observed to expected returns was lower for wide-ranging writers in all four settings. The narrowest group supplied only 16, 6, 17 and 22 returns. Only in III did the interval for the difference in ratios exclude zero (Appendix~\ref{app:persistence}).

\subsection{Did the same pairs keep meeting?}

Could a member who stopped hearing from B hear from B again later? For the March and June starts, we followed pairs for eight weeks after the first list closed. Weeks 1--4 correspond to the last period in Figure~\ref{fig:paths}\textbf{b}, weeks 5--8 to the next baseline. Shared strata retained 137,585 of 138,485 lists.

Of 397,703 initial ties, B answered others in 222,813 early and 200,242 later, with 167,155 in common. I led IV in returns by 2.279 and 2.113 points (Table~\ref{tab:pairedwindows}). Answering both F and others requires at least two addressees. Requiring at least two in each period left 129,554 pairs from 65,933 lists.

In 1,127 pairs B answered F in weeks 5--8. In 895 of them B had sent no reply to F in weeks 1--4. In 160 of these pairs F had heard from nobody. In the other 735 the member received replies in both periods but heard from B only in the second.

Which pairs were most likely to meet again? Of 1,764 early returns, 232 recurred. With and without an early return, later rates were 18.94\% and 3.02\% in I, 5.75\% and 0.21\% in IV. These differences exceeded those under a redraw of later lists by 9.27 points [4.20, 14.70] in I and 3.80 [1.42, 6.72] in IV. The contrast between these excesses was uncertain (5.47 [$-0.38$, 11.36]).

Which pairs accounted for the gap between small and large forums? Early returns were rare even in I (3.933\% versus 0.409\% in IV). The gap was 3.524 points early and 3.415 later (change $-0.109$ [$-1.016$, 0.816]). The many pairs without an early return supplied 2.694 points of the standardized later gap (78.87\% [70.64, 86.41]). The 735 pairs with other replies early contributed 1.923 points and the 160 with no replies 0.771.
\par Both reallocations also put most of the later gap in returns in weeks 5--8 alone. Redrawing only later lists gave 1.683 of 2.011 points (83.68\%). The observed contribution was 1.011 points larger, yet the share difference was $-4.81$ points [$-10.63$, 0.42]. Redrawing both periods independently let each pair change early status. This gave 1.806 of 2.011 points (89.79\%, share difference $-10.91$ [$-18.56$, $-4.01$]). The 0.721 points from pairs returning twice exceeded expectation by 0.393 under the first draw and by 0.516 under the second (Appendix~\ref{app:lists}).
\par By weeks 5--8, the two groups had nearly equal ratios of actual to expected returns despite the absolute gap.

\FloatBarrier
\section{How a whole list changes the picture}

\begin{figure}[!b]
\centering
\def\panelletters{}
\includegraphics[width=\linewidth]{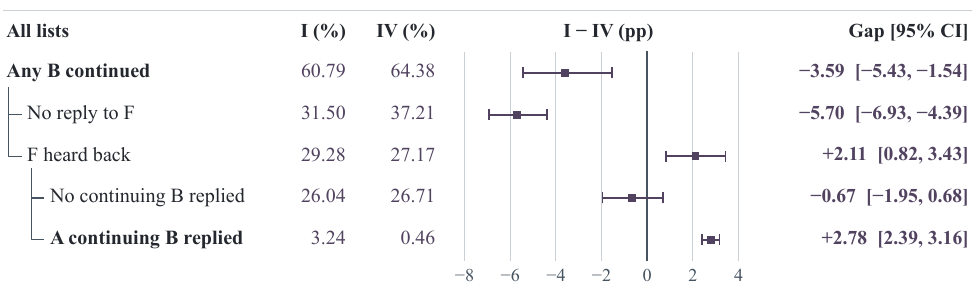}
\caption{\textbf{When an earlier responder kept writing, who answered F?} Every row uses all initial lists in the group. The branches first show whether F heard back, then whether at least one outside writer both answered F and replied to others. Standardized gaps compare I with IV in percentage points, with 95\% intervals from 2,000 forum draws.}
\label{fig:destinations}
\end{figure}

Suppose four outsiders answered F and all four answered others in the next period. If one returns, a quarter of the original choices register a return. Asking whether F heard from \emph{any} earlier outsider gives that one reply the full weight of the encounter. We now count each list once (Figure~\ref{fig:destinations}).

\subsection{When an outside responder keeps writing}

Before adjustment, per hundred initial lists IV had 15.17 more with a continuing B. In 9.46 of these F went unanswered and in 5.71 F heard back. Holding the mix of initial encounters constant changed where this advantage appeared.

After adjustment, 60.79\% of initial lists in I and 64.38\% in IV included a continuing outside responder. IV's 3.59-point lead came entirely from cases where F went unanswered. Per hundred lists IV had 5.70 more of these and 2.11 fewer with both a continuing B and a reply to F (Figure~\ref{fig:destinations}). With one preselected B, IV had 0.525 fewer of the latter cases (95\% interval for I minus IV [$-0.636$, 1.785]).

A member can still be writing when the replies stop. Members who wrote but received no reply accounted for 2.82 [2.01, 3.54] of the 5.70 points. When F wrote and at least one B continued, 16.50\% in I and 24.04\% in IV went unanswered.

Within strata, a continuing B and a reply to F coincided about half a point more often than expected under independence in both groups. Comparing members within the same forum left fewer observations and a less precise contrast (Appendix~\ref{app:sensitivity}).

\subsection{Which previous responders came back?}

Of 2,819 lists with a returning name, 2,597 included a returning outsider. When at least one outsider continued, the chance of hearing from a continuing outsider was 4.62 points higher in I than in IV (Table~\ref{tab:link}). Following one preselected B who continued gave 2.22 points.

The questions coincide on the 93,085 first lists with B alone. In the 47,091 cases where B continued, F heard from nobody in 30,684, only from others in 16,187 and from B in 220 (0.47\%, or 1.34\% among the 16,407 with replies).

In another 13,874 cases F heard back but B sent no replies (13,837) or answered only F (37), bringing returns to 257. In a separate 37 of the 16,407 above, F answered B without hearing from B. In 15 the earlier one-way tie reversed. In 22 the pair had previously exchanged replies in both directions (Appendix~\ref{app:people}).

Counting any outside return, I led IV by 3.01 points [2.60, 3.40] (3.53\% versus 0.52\%, Table~\ref{tab:listdetail}). Lists with several names both times contributed 2.41 points [2.06, 2.75]. Single-person first lists contributed just 0.34 [0.21, 0.48] despite carrying 48.98\% of the weight (Appendix~\ref{app:sensitivity}).

\FloatBarrier
\subsection{Did the same person do both?}

Suppose two outside writers, B and C, answered F during the pause. In the next period B replies only to F and C replies only to somebody else. F has heard from an earlier outsider and an earlier outsider is answering others. Yet the two writers have divided these roles between them.

Of 68,229 lists where F heard back and at least one B answered others, 109 split these roles. In 2,415 cases the same person did both. Figure~\ref{fig:destinations} combines the split cases with those where no B returned. Table~\ref{tab:link} separates them and asks what a member who heard back actually received.

\begin{table}[!htbp]
\centering
\caption{Did F hear from an outside responder who also answered others?}
\label{tab:link}
\small
\setlength{\tabcolsep}{3pt}
\renewcommand{\arraystretch}{1.18}
\begin{tabular*}{.98\linewidth}{@{\extracolsep{\fill}}lrrr@{}}
\toprule
Outcome & Smallest & Largest & Gap [95\% CI]\\
\midrule
\multicolumn{4}{@{}l}{\emph{At least one outside responder answered others}}\\[1pt]
F received any reply & 48.18 & 42.21 & 5.97 [4.54, 7.39]\\
F heard from a continuing B & 5.33 & 0.72 & 4.62 [4.00, 5.24]\\
\addlinespace
\multicolumn{4}{@{}l}{\emph{At least one outside responder answered others and F also heard back}}\\[1pt]
No B returned & 88.31 & 98.20 & $-9.90$ [$-11.23$, $-8.61$]\\
One B answered F alone, another answered others & 0.62 & 0.10 & 0.52 [0.24, 0.81]\\
The same B replied to F and others & 11.07 & 1.70 & 9.37 [8.11, 10.65]\\
\bottomrule
\end{tabular*}
\par\smallskip
\parbox{.98\linewidth}{\small\emph{Note.} Each list counts once. The upper panel requires a continuing outside responder. The lower panel also requires a reply to F and separates three mutually exclusive outcomes. In the middle row every returning B answered F alone. Gaps are standardized percentages in I minus those in IV, in percentage points.}
\end{table}

Across all initial lists, a continuing B and a reply to F without any B returning occurred about equally often (25.86\% versus 26.68\%). What differed was how often a single writer filled both roles. Among members who heard back while an outsider continued, 11.07\% in I and 1.70\% in IV heard from a continuing outsider.

The 3.01-point gap for any outside return exceeded expectations by 0.89 points with distinct senders and 0.67 with degrees fixed. Among lists with an outside return, F more often replied to a returning B in I. For a preselected B the interval for this share difference included zero (Appendix~\ref{app:sensitivity}).

\FloatBarrier
\section{When one person becomes the member's only source of replies}

Of 118,326 lists with several responders, 18,291 narrowed to one. That one writer now determines whether the member hears from a former partner. The member might in turn be one of many people that writer answers. We pool all sizes and count each list once.

\emph{Who occupied the one remaining place?} An earlier outside responder returned in 249 cases (1.36\%, against 76.23 returns expected). In 206 this writer also answered others. A draw from all writers except F, weighted by how many people each answered in that forum and period, gave only 73.98 such cases in expectation. An earlier writer who also reached others occupied the remaining place more often than this forum-wide allocation predicted.

\begin{figure}[!htbp]
\centering
\def\panelletters{}
\includegraphics[width=\linewidth]{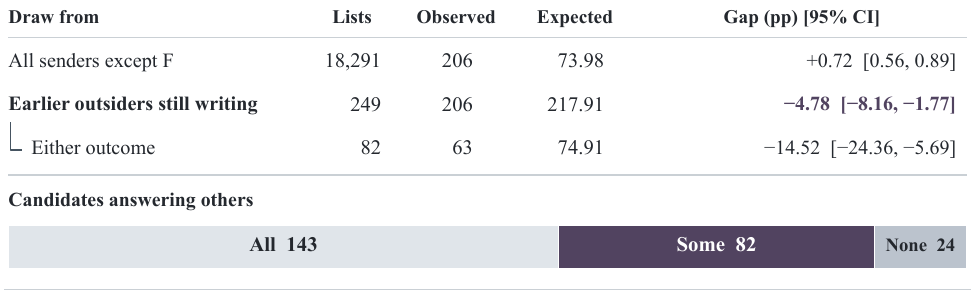}
\caption{\textbf{One responder for F, several recipients for the writer.} The first two rows count the same 206 returns, pooling all sizes. Each list counts once. The bar groups the 249 lists in row two by how many candidates would also answer others. Only the middle segment allows either outcome. Gaps are observed minus expected rates in percentage points with 95\% intervals from 2,000 forum draws.}
\label{fig:contract}
\end{figure}

\emph{Which earlier writer returned?} Take just the 249 lists where the member actually heard from an earlier outsider. For each, draw among earlier outside responders who wrote again, still weighting by their later reach. Now the expected number who also answered others rises to 217.91. The same 206 cases amount to a shortfall of 4.78 points (Figure~\ref{fig:contract}).

The two draws answer different questions. An earlier writer competes with all forum senders except F in the first draw and only with earlier outsiders who wrote again in the second. Each actual return list now counts equally. Dividing 73.98 by 76.23 would give more weight to lists on which a return was already likely.

Only some lists let the identity of the writer affect this outcome. In 58 of the 249 cases only one B wrote again. In 143 cases every eligible writer would also have answered others, and in 24 none would have. The entire shortfall came from 82 cases in 77 forums where either outcome was possible. In 63 B also answered others, against 74.91 expected (76.83\% versus 91.35\%, gap $-14.52$ points [$-24.36$, $-5.69$]).

On 129 of the 249 returns B answered fewer people than before. Even among these, B still reached at least eight others both times in 56 cases (Appendix~\ref{app:lists}). The member's incoming contacts could narrow to one while that writer kept a wide circle of addressees.

The asymmetry also ran the other way. On 120 of 2,597 lists with an outside return, F heard from several people while every returning B answered F alone. On 2,148, a continuing B returned alongside someone absent from the first list (Appendix~\ref{app:sensitivity}).

\FloatBarrier
\section{What continuing participation means for a member}

Two members each heard from five people (Figure~\ref{fig:paths}\textbf{b}). We could count the people who answered them and check whether their shared writer was still participating. Both measures would make their experiences look alike. What did each member lose or keep?

\subsection{One contributor in several members' histories}

Studies of contributor turnover ask which writers stay \citep{butler2001,panek2018}. Studies of personal networks ask which discussion partners stay \citep{small2015,choi2018}. We can connect the two by following a writer who disappears from one member's list into exchanges with other people. Even when every name changed, a writer chosen from the earlier list was still answering others more than half the time.

One reply can establish a writer's continued participation for several members, yet renew contact with just one. Even writers who reached enough people to answer every earlier recipient rarely reached them all. Rare returns alone could produce that pattern. Most of the return gap came from writers on just one eligible list.

A writer who answers many people might have little time for any one recipient. Did members who met such a writer hear from that person less often? In every size group we saw the opposite. Among writers who continued, those who had initially answered many people were more likely to return to the member than those who had answered that member alone. They also went on to reach more people.

The mix of writers mattered differently for the two outcomes. Starting with date and recipient activity alone, balancing writers' previous activity and reach narrowed the large-forum lead in continuation from 11.599 to 1.845 points. The small-forum lead in conditional return grew slightly, from 2.105 to 2.247. The change beyond what contact counts predicted was uncertain. We cannot tell how individual writers divided their time.

\subsection{When both people still have other contacts}

A member can have other sources of replies while a writer has other people to answer. Even then, a reply between those two people was more common in small forums. A public contribution may reach a wider audience, but a direct reply identifies a particular addressee \citep{osullivan2018}. Work on discussion depth and a sense of community \citep{weld2026} invites a further question. Which of these exchanges do members experience as continuing relationships?
\par Was the small-forum advantage concentrated among pairs with an observable history? The initial mix of one-way and reciprocal exchanges accounted for little of the gap. Where we could look back 24 weeks, pairs with no visible earlier exchange in that forum contributed 1.886 of 2.082 points (Table~\ref{tab:history}).
\par Answering ten people reaches a smaller share of a larger forum. Allowing replies to cross discussions reproduced much of the absolute gap. Small forums had more returns above expectation per hundred continuing choices. In large forums a return stood out more against a low expectation. Holding I fixed, raising IV's expectation from 0.096\% to 0.175\% would equalize these multiples.
\par The chance of meeting again may depend on where people gather \citep{feld1981,ren2007,hwang2021}. Even when we preserved the numbers of partners with contacts in common during the encounter, returns reached 1.36 and 2.53 times expectation. Those shared contacts can form during the encounter itself.
\par On MathOverflow \citep{stack2024}, restricting comparison writers to the original question page reduced a reply difference from 1.049 to 0.143 points [$-0.540$, 0.855]. Only 28 of 1,889 cases involved a reverse reply on another page (Appendix~\ref{app:writerchecks}). That comparison changes both platform and direction.
\par An interruption in replies from one person can pass unnoticed in a record of who received replies. In 735 pairs, the member heard from someone in both four-week periods but from the earlier writer only in the second. For the fixed pairs, returns in the later period alone supplied nearly four fifths of the later gap. Both reallocations also put most of the gap in that outcome. Returns in both periods contributed more than either allocation predicted.

Responders absent from the first list often joined returning partners. Of 2,473 second lists with several responders and a returning name, 2,468 included someone absent from the first list. Even with enough earlier writers still active to fill every place, someone else appeared on 832 of 837 lists.
When a member's list shrank from several responders to one returning outsider, that writer usually answered others too, though less often than expected given the later reach of the earlier outside responders. A reply can be unique at one end and one of many at the other.

\subsection{Whose replies are visible?}

In forums with sustained weekly activity, we followed accounts with at least 50 comments sitewide in 2014. Omitting less frequent commenters can hide a return, leave a list empty or make a responder appear to be the only one. Only one forum appeared at both size extremes. These comparisons describe different settings and cannot establish how a forum would change as it grew.

The sole responder's pause makes a change of source easy to see. Both rankings also appeared when A kept answering others. Comparisons that split these cases by whether A still answered F covered fewer encounters. Requiring six forums per group within each stratum retained 58.05\% of that comparison's weight (Tables~\ref{tab:pausesize} and~\ref{tab:coverage}).
\par\begin{samepage}
Only one pause in five brought an outside reply. When that happened, members of the largest forums more often met a writer who kept answering others. Members of the smallest forums more often heard from that same writer again.
\par A forum can keep its writers and a member can keep receiving replies while the names change. In our example, two members heard from five people each. Only one heard again from the writer they had shared.\end{samepage}
\bibliographystyle{unsrtnat}
\bibliography{references}
\clearpage
\appendix
\setcounter{table}{0}
\renewcommand{\thetable}{A\arabic{table}}
\renewcommand{\theHtable}{appendix.\arabic{table}}
\setcounter{equation}{0}
\renewcommand{\theequation}{A\arabic{equation}}
\renewcommand{\theHequation}{appendix.\arabic{equation}}
\section{Computational evidence}
\label{app:evidence}
\subsection{Which members enter the comparisons?}
\label{app:entry}

F wrote at baseline and heard only from A. A paused on 52.82\% of occasions in I and 42.07\% in IV. Relative to all baseline occasions, entry was 9.86\% in I and 8.34\% in IV. The second list can be empty.

\begin{table}[!htbp]
\centering
\caption{Which recipients entered the size comparisons?}
\label{tab:entry}
\small
\renewcommand{\arraystretch}{1.13}
\begin{tabular*}{.98\linewidth}{@{\extracolsep{\fill}}lrrrrrr@{}}
\toprule
Accounts & Forums & At baseline & A paused & Any reply & Outside reply & Further reply\\
\midrule
$\leq416$ & 698 & 126,908 & 67,037 & 12,718 & 12,513 (18.67\%) & 5,189\\
417--730 & 583 & 159,330 & 81,086 & 15,302 & 15,117 (18.64\%) & 6,122\\
731--1,680 & 571 & 324,590 & 152,955 & 29,691 & 29,398 (19.22\%) & 12,322\\
$>1{,}680$ & 391 & 1,852,175 & 779,253 & 154,804 & 154,383 (19.81\%) & 64,878\\
\midrule
Total & & 2,463,003 & 1,080,331 & 212,515 & 211,411 (19.57\%) & 88,511\\
\bottomrule
\end{tabular*}
\par\smallskip
\parbox{.98\linewidth}{\small\emph{Note.} Forums contributed outside replies and can enter several groups. The baseline column counts recipient occasions before testing for a pause. Subsequent columns are nested. Percentages use all pauses in the same row.}
\end{table}

\paragraph{Where outside responders came from.}
Of 626,138 first-follow-up ties, 619,552 were outside ties (336,768 from baseline senders, 14,435 from other visible accounts, 268,349 from accounts absent at baseline). A appeared on 104 second lists, 94 with complete turnover, including 24 with A alone.

Before requiring a reply during A's pause, we compared baseline senders with no direct exchange with F in the preceding eight weeks. Excluding A and F, A's contacts supplied 3,268 of 340,036 ties from 7,419,773 of 24,962,004,288 pairs. Rates per 10,000 were 4.404 for contacts and 0.135 for outsiders.

Within forum, start and F, we matched candidates on sending any reply in the four weeks before baseline and on baseline incoming and outgoing counts (0, 1, 2--3, 4--7, $\geq8$). We averaged equally over cells with both types, then over 776,959 supported observations in 1,706 forums. Rates per 10,000 were 6.574 and 3.912 (gap 2.662 [2.137, 3.291]).

\paragraph{A common mix of earlier participation.}
Median forum sizes in I--IV were 280, 558, 1,025 and 3,388. Strata $s$ combine start, F's first-follow-up sending and receiving bands and the list maximum band. With counts $n_{sg}>0$ for all groups and cell means $\bar y_{sg}$ we use
\begin{equation}
w_s=\left(\sum_g\frac{1}{n_{sg}}\right)^{-1},\qquad
\widehat P_g(Y)=\frac{\sum_s w_s\bar y_{sg}}{\sum_s w_s}.
\label{eq:weights}
\end{equation}
A small cell limits the weight for all groups. Of 209,993 observations (12,493 in I and 153,129 in IV), 87,864 had a later reply. The gap for all different responders shifted by 3.98 points [3.34, 4.50], from $-3.41$ through $+0.03$ to $+0.57$.

We resample 1,711 whole forums 2,000 times, rebuilding support, weights and contrasts. Brackets give pointwise 95\% percentile intervals. Gaps use unrounded estimates, I minus IV unless specified.

\paragraph{One responder per observation.}
Let $e_{ib}$ indicate whether $b$ answered someone besides F in the second follow-up and $r_{ib}$ whether $b$ replied to F. For $w_i=w_s/n_{sg}$ in group $g$, Table~\ref{tab:person}'s return rate among continuing responders is
\[
\frac{\sum_i w_i\,|O_i|^{-1}\sum_{b\in O_i}e_{ib}r_{ib}}
{\sum_i w_i\,|O_i|^{-1}\sum_{b\in O_i}e_{ib}}.
\]
Choosing only among those who continued would give each list with such a person full weight. To include replies to F alone, replace $e_{ib}$ by $\max(e_{ib},r_{ib})$ in both sums.

B answered others on 347,026 of 619,552 ties and returned on 3,176 of those (0.915\%). With equal list weights the ratio was 698.696 to 112,776.917 (0.620\% [0.523, 0.739]). Of 3,388 repeat ties, 212 involved replies to F alone. Shared strata retained 3,374 repeats, 210 to F alone.

B answered others while F went unanswered in 24.370\% and 29.014\% of selections in I and IV (stratum products 24.997\% and 29.613\%). Given no reply, B continued in 42.16\% versus 46.90\%. Given a reply, rates were 48.99\% versus 52.83\%. The first IV-minus-I gap exceeded the second by 0.911 points [$-0.866$, 2.660].

\clearpage
\subsection{Which partners stayed in touch?}
\label{app:people}
\paragraph{Disappearance from one member's list.}
Complete turnover means $S_2\ne\varnothing$, $S_1\cap S_2=\varnothing$ (70,571 recipients in 1,685 forums). For $X=S_1$ or $O$, with $a_X$ still sending, each case contributes $\mathbf{1}(a_X>0)$ for anyone and $a_X/|X|$ for a selected person.

\begin{table}[!htbp]
\centering
\caption{Who was still answering other people when the member's entire list changed?}
\label{tab:turnoverpeople}
\small
\renewcommand{\arraystretch}{.92}
\setlength{\tabcolsep}{3pt}
\begin{tabular*}{.98\linewidth}{@{\extracolsep{\fill}}lrrrrr@{}}
\toprule
& & \multicolumn{2}{c}{Complete list} & \multicolumn{2}{c}{Outside responders}\\
\cmidrule(lr){3-4}\cmidrule(lr){5-6}
First list & Cases & Any & Selected & Any & Selected\\
\midrule
\multicolumn{6}{@{}l}{\emph{Each case weighted equally, all forums}}\\
One person & 30,024 & 53.91 & 53.91 & 53.91 & 53.91\\
Several people & 55,668 & 88.98 & 57.91 & 88.60 & 57.62\\
All & 85,692 & 76.69 & 56.51 & 76.45 & 56.32\\
\addlinespace
\multicolumn{6}{@{}l}{\emph{Standardized by earlier activity, all first lists}}\\
$\leq416$ accounts & 4,718 & 67.64 & 47.73 & 66.69 & 47.09\\
417--730 & 5,689 & 68.57 & 49.06 & 67.85 & 48.53\\
731--1,680 & 11,601 & 67.14 & 48.50 & 66.59 & 48.15\\
$>1{,}680$ & 63,049 & 71.04 & 52.66 & 70.91 & 52.56\\
Smallest minus largest & & $-3.40$ & $-4.93$ & $-4.21$ & $-5.47$\\
\addlinespace
\multicolumn{6}{@{}l}{\emph{Standardized, by number of people on the first list}}\\
One, smallest forums & 1,924 & 46.06 & 46.06 & 46.06 & 46.06\\
One, largest forums & 21,326 & 48.93 & 48.93 & 48.93 & 48.93\\
Several, smallest forums & 2,794 & 81.72 & 48.81 & 80.15 & 47.77\\
Several, largest forums & 41,723 & 85.65 & 55.12 & 85.42 & 54.96\\
\bottomrule
\end{tabular*}
\par\smallskip
\parbox{.98\linewidth}{\small\emph{Note.} Rates are percentages. Cases are unweighted. Equation~\ref{eq:weights} precedes conditioning on turnover or list size. Shared strata retained 85,057 complete turnovers.}
\end{table}

Of 304,690 earlier ties, 301,959 were outside ties. Selecting from $O$ lowered the rate by 0.188 points [0.153, 0.230]. Looking for any continuing B raised it by 20.12 [19.56, 20.62]. The standardized one-B gap was $-5.47$ [$-7.40$, $-3.32$].

\paragraph{Did F initially reply to B?}
Ties and returns are counts. The remaining columns give percentages. Share uses all choices. Activity means answering others. Actual and expected returns require activity, updated under the draw.

\noindent\begin{minipage}{\linewidth}\small
\begin{tabular*}{\linewidth}{@{\extracolsep{\fill}}lrrrrrr@{}}
\toprule
First exchange & Ties & Returns & Share & Activity & Actual & Expected\\
\midrule
B to F only, I & 13,820 & 172 & 50.285 & 43.588 & 2.314 & 1.546\\
B to F only, II & 18,598 & 201 & 52.730 & 43.692 & 1.238 & 0.864\\
B to F only, III & 38,050 & 278 & 54.130 & 44.622 & 0.855 & 0.522\\
B to F only, IV & 284,012 & 661 & 61.641 & 48.466 & 0.223 & 0.083\\
Both directions, I & 13,798 & 280 & 49.715 & 46.516 & 2.672 & 1.557\\
Both directions, II & 16,926 & 253 & 47.270 & 47.354 & 1.942 & 0.939\\
Both directions, III & 35,062 & 446 & 45.870 & 46.902 & 1.370 & 0.607\\
Both directions, IV & 186,836 & 873 & 38.359 & 50.283 & 0.371 & 0.116\\
\bottomrule
\end{tabular*}\end{minipage}\par\smallskip
Among continuing responders, 51.34\% of first exchanges in I and 39.23\% in IV went both ways. Weighting this share difference by the mean two-way advantage in return rates gave 0.031 points [$-0.007$, 0.067]. Within-type differences contributed 2.186 [1.806, 2.567]. Requiring both types in all groups kept 176,618 lists and 3,059 returns in 167 strata. With eight cell totals in Equation~\ref{eq:weights}, gaps were 2.521 [1.882, 3.292] after one-way and 2.494 [2.014, 2.982] after two-way ties.

\paragraph{Checking the reverse direction.}
F replied to a former partner in 719 complete turnovers (0.95\% of 75,937 where F wrote). In 677 a former partner still answered others. Of 16,407 single-B cases with F hearing back and B answering others, 107 had only B replying within the pair, 113 both directions, 37 only F and 16,150 neither. Of the 37, 15 reversed a one-way contact and 22 retained one direction.

\paragraph{When B returned.}
Of 3,164 returns by continuing B, 692 ran only from B to F in both windows. Given continuation these occurred in 0.581\% and 0.078\% of selections (gap 0.503 [0.348, 0.662]). Returns with F replying at least once occurred in 1.917\% and 0.203\% (gap 1.714 [1.405, 2.033]), or 76.74\% and 72.13\% of returns (gap 4.607 [$-2.767$, 11.453]). Order within windows is unknown.

\clearpage
\subsection{How much repeat contact follows from the distribution of replies?}
\label{app:opportunities}

\paragraph{Distinct senders.}
In the later forum network, $V$ contains all senders except F. Sender $b$ answered $d_b$ people. For $k=|S_2|$, the coefficient $E_k(U)$ of $z^k$ in $\prod_{b\in U}(1+d_bz)$ sums products of degrees over all distinct lists of length $k$. For $k>0$, the chances of any return from $O$ and of including $b\in O\cap V$ are
\begin{equation}
\pi_O=1-\frac{E_k(V\setminus O)}{E_k(V)},\qquad
u_b=\frac{d_b E_{k-1}(V\setminus\{b\})}{E_k(V)}.
\label{eq:outside}
\end{equation}
For $k=0$ both probabilities are zero. For $b\notin V$, $u_b=0$. In Appendix~\ref{app:entry} replace $(e_{ib}r_{ib},e_{ib})$ by $(u_b,1)$ if $d_b\geq2$, $(0,1-u_b)$ if $d_b=1$, and $(0,0)$ otherwise.\par Among continuing B, the share with at least two addressees (75.25\% in I, 76.01\% in IV) times return among them (3.319\%, 0.370\%) gives the return rate. Their contributions were $-0.014$ and $+2.231$ points. Under the draw, shares of 75.09\% and 75.97\% and rates of 2.066\% and 0.126\% contributed $-0.010$ and $+1.465$.

\paragraph{Complete turnover.}
Here we draw $k$ ties without replacement, allowing repeated senders. With $d$ of $M$ eligible ties from $S_1$, return probability is $1-\binom{M-d}{k}/\binom{M}{k}$ (infeasible coefficients zero). Among those hearing back, $u=(65{,}719+2{,}819)/88{,}511$ had an earlier responder still writing. Every return requires one. For return rate $r$, the share after complete turnover is $(u-r)/(1-r)$. Rates of 3.185\% observed, 1.765\% drawing ties and 1.746\% drawing distinct senders (replace $O$ by $S_1$ in Equation~\ref{eq:outside}) give 76.692\%, 77.029\% and 77.033\%.

\paragraph{Preserving all degrees.}
In 4,857 later networks we proposed swapping targets of two uniformly drawn directed edges, rejecting loops and duplicates (94.05\% accepted). Two runs from each observed graph of $m$ edges used $6m$ initial proposals and eight states spaced $m$ proposals apart, counting rejections. We averaged eligibility and returns before division. Gaps were 1.672 and 1.620 points (75.44\%, 73.08\% of observed), IV expectations 0.09782\% and 0.10573\% (multiples 2.87, 2.66). First and last halves gave gaps of 1.618 and 1.674. These runs cannot establish access to every graph with these degrees.

\begin{table}[!htbp]
\centering
\caption{Return rates for a continuing responder under two forum-wide allocations}
\label{tab:persondetail}
\small
\renewcommand{\arraystretch}{1.12}
\setlength{\tabcolsep}{3.2pt}
\begin{tabular*}{\linewidth}{@{\extracolsep{\fill}}lrrrr@{}}
\toprule
& \multicolumn{2}{c}{Return rate, \% [95\% CI]} & Excess, points & Actual / expected\\
\cmidrule(lr){2-3}
Accounts & Actual & Expected & [95\% CI] & [95\% CI]\\
\midrule
\multicolumn{5}{@{}l}{\emph{Draw distinct senders}}\\
$\leq416$ & 2.498 [2.136, 2.898] & 1.552 [1.442, 1.663] & 0.946 [0.612, 1.308] & 1.61 [1.40, 1.83]\\
417--730 & 1.585 [1.355, 1.813] & 0.901 [0.835, 0.971] & 0.684 [0.472, 0.889] & 1.76 [1.53, 1.98]\\
731--1,680 & 1.098 [0.970, 1.242] & 0.562 [0.522, 0.615] & 0.535 [0.419, 0.661] & 1.95 [1.74, 2.19]\\
$>1{,}680$ & 0.281 [0.231, 0.346] & 0.096 [0.075, 0.124] & 0.185 [0.150, 0.227] & 2.93 [2.59, 3.31]\\
Gap (points) & 2.217 [1.848, 2.598] & 1.456 [1.340, 1.569] & 0.761 [0.419, 1.117] & \\
\addlinespace
\multicolumn{5}{@{}l}{\emph{Preserve all incoming and outgoing degrees}}\\
$\leq416$ & 2.498 [2.136, 2.898] & 1.748 [1.598, 1.896] & 0.750 [0.423, 1.102] & 1.43 [1.24, 1.63]\\
417--730 & 1.585 [1.355, 1.813] & 1.016 [0.923, 1.116] & 0.569 [0.356, 0.780] & 1.56 [1.35, 1.78]\\
731--1,680 & 1.098 [0.970, 1.242] & 0.617 [0.561, 0.685] & 0.481 [0.363, 0.606] & 1.78 [1.58, 2.01]\\
$>1{,}680$ & 0.281 [0.231, 0.346] & 0.102 [0.079, 0.132] & 0.179 [0.145, 0.220] & 2.76 [2.41, 3.14]\\
Gap (points) & 2.217 [1.848, 2.598] & 1.646 [1.492, 1.796] & 0.571 [0.236, 0.933] & \\
\bottomrule
\end{tabular*}
\par\smallskip
\parbox{.98\linewidth}{\small\emph{Note.} Each allocation updates who answers others. Gaps use Table~\ref{tab:person}'s weights. The upper-panel difference in multiples was $-1.317$ [$-1.761$, $-0.901$]. Lower intervals fix simulation means. Before standardization the upper panel's expected rates in I and IV were 1.455\% and 0.125\% (multiples 1.63 and 2.68).}
\end{table}
\paragraph{Changing the reference.} Let $p_g$ and $u_g$ be the observed and expected rates. Raising only $u_{\mathrm{IV}}$ to $p_{\mathrm{IV}}u_{\mathrm I}/p_{\mathrm I}$ equalizes multiples (0.175\% for distinct senders, 0.197\% for fixed degrees). Scaling both expected rates by $(p_{\mathrm I}-p_{\mathrm{IV}})/(u_{\mathrm I}-u_{\mathrm{IV}})$ equalizes excesses (factors 1.523 and 1.347).
\paragraph{Contributions to the initial gap.}
Let $C$ and $R$ be continuation and conditional return rates. With $\Delta$ denoting I minus IV and bars two-group means, $\Delta(CR)=\bar R\,\Delta C+\bar C\,\Delta R$. The two terms give $-0.057$ [$-0.085$, $-0.027$] and $+1.044$ [0.865, 1.232] points. Per 10,000 choices, the gap was 98.69 with terms $-5.72$ and $+104.42$ rounded separately. Fixing $R$ at IV or I gives offsets of 1.16 or 10.29.
\clearpage
\paragraph{Receiving a reply, list length and inclusion of B.}
For Table~\ref{tab:lengthB}, $R=pq$. Here $p$ is the probability F heard back given B answered others, and $q$ the probability B returned given both events. In $\Delta(pq)=\bar q\,\Delta p+\bar p\,\Delta q$, the terms contribute 0.151 [0.100, 0.204] and 2.066 [1.710, 2.415] points. Drawing distinct senders gives 0.090 [0.062, 0.119] and 1.366 [1.264, 1.468].

Among selections satisfying both conditions, let $s_j$ be the share with later list length in band $j$ and $r_j$ the conditional return rate in that band. Substituting $q=\sum_j s_j r_j$ gives
\[
\Delta(pq)=\bar q\,\Delta p
+\bar p\sum_j \bar r_j\,\Delta s_j
+\bar p\sum_j \bar s_j\,\Delta r_j.
\]
Each split averages the two possible substitution orders. We repeat the decomposition in each forum draw. The reference uses its own length shares after updating who qualifies as continuing.

\begin{table}[!htbp]
\centering
\caption{Return of the selected responder by list length and contributions to the gap}
\label{tab:lengthB}
\small
\setlength{\tabcolsep}{2pt}
\renewcommand{\arraystretch}{1.10}
\begin{tabular*}{\linewidth}{@{\extracolsep{\fill}}lrrrrrrrrrrr@{}}
\toprule
& & \multicolumn{2}{c}{Share $s_j$ (\%)} & \multicolumn{4}{c}{Observed $r_j$ (\%)} & \multicolumn{4}{c}{Expected $r_j$ (\%)}\\
\cmidrule(lr){3-4}\cmidrule(lr){5-8}\cmidrule(lr){9-12}
$k$ & Lists & I & IV & I & II & III & IV & I & II & III & IV\\
\midrule
1 & 22,326 & 36.03 & 35.32 & 2.140 & 1.494 & 1.298 & 0.432 & 1.214 & 0.653 & 0.449 & 0.067\\
2--3 & 21,417 & 35.35 & 31.65 & 4.957 & 3.200 & 2.101 & 0.531 & 2.609 & 1.525 & 0.917 & 0.155\\
4--7 & 14,853 & 20.28 & 20.94 & 7.951 & 4.938 & 2.906 & 0.850 & 5.350 & 3.068 & 1.854 & 0.313\\
$\geq8$ & 9,099 & 8.34 & 12.09 & 15.669 & 10.426 & 7.450 & 1.546 & 11.122 & 7.277 & 4.415 & 0.793\\
\bottomrule
\end{tabular*}

\smallskip
\begin{tabular*}{\linewidth}{@{\extracolsep{\fill}}lrrr@{}}
\toprule
Contribution to $\Delta(pq)$ & Observed & Distinct senders & Observed minus expected\\
\midrule
Any reply to F & 0.151 [0.100, 0.204] & 0.090 [0.062, 0.119] & 0.060 [0.036, 0.091]\\
List length mix & $-0.105$ [$-0.159$, $-0.058$] & $-0.081$ [$-0.111$, $-0.051$] & $-0.024$ [$-0.058$, 0.002]\\
B within length bands & 2.171 [1.818, 2.531] & 1.446 [1.351, 1.542] & 0.725 [0.391, 1.059]\\
Total & 2.217 [1.848, 2.598] & 1.456 [1.340, 1.569] & 0.761 [0.419, 1.117]\\
\bottomrule
\end{tabular*}
\par\smallskip
\parbox{.98\linewidth}{\small\emph{Note.} Lists count observations with a reply to F and at least one B replying elsewhere. Shares use standardized selection weights. The lower panel gives percentage points, I minus IV. Intervals use unrounded contrasts in 2,000 paired forum draws.}
\end{table}

On 67,695 supported occasions F heard back and at least one B answered others. Of 192,140 eligible ties, 3,164 recurred. The 4.756-point gap in $q$ comprised $-0.241$ points [$-0.365$, $-0.135$] from length composition and 4.998 [4.184, 5.825] within bands. Using mean observed shares gave 5.663\% and 0.665\%. Applying them to the reference left an excess gap of 1.674 [0.910, 2.451].

The 28 exact lengths shared by all groups for both observed and drawn lists retained 66,980 occasions and 2,514 repeat ties. The 715 excluded occasions supplied 650 of 3,164 raw repeats. Yet I and IV retained 99.90\% and 99.04\% of eligible weight and 99.09\% and 95.81\% of repeat weight. Aligning length frequencies raised the gap in $q$ from 4.735 to 4.945 points [4.108, 5.727], exceeding the aligned reference by 1.665 [0.913, 2.442]. Histories may still differ within lengths. I and IV alone shared 31 lengths (aligned gap 4.983 [4.153, 5.775]).
\paragraph{Who replied when F heard from just one writer?}
Of 3,164 returns, 261 had B as F's only responder and 2,903 had others too, including 2,895 with someone absent from $S_1$. Among continuing writers, being F's only responder contributed $p\,s_1r_1$, or 0.3539\% in I and 0.0625\% in IV (gap 0.291 points [0.162, 0.436]). Returns alongside others contributed $p\sum_{j>1}s_jr_j$, or 2.144\% versus 0.218\% (gap 1.925 [1.593, 2.268]).

Recomputing eligibility, $p$, $s_j$ and $r_j$ under Equation~\ref{eq:outside} gave gaps of 0.192 [0.171, 0.212] and 1.264 [1.154, 1.375]. Excesses were 0.100 [$-0.024$, 0.240] and 0.661 [0.368, 0.966]. The shares arising on lists with several names were 86.85\% observed and 86.83\% expected (difference 0.019 points [$-5.437$, 5.212]). Both gaps were positive in every draw. In IV, the observed rate for $k=1$ was 6.46 times expectation, compared with 1.95 for $k\geq8$.
Requiring a reply from someone absent from $S_1$ gave rates of 4.74\% and 0.53\% (gap 4.212 points [3.484, 4.964]). Removing lists confined to $S_1$ from both expected totals gave a gap of 2.743. Drawing one person from each second list, weighting each return by $1/k$, gave a 1.675-point gap [1.274, 2.084] in drawing B given receipt, or 0.782 [0.600, 0.971] when empty lists counted as no match.

After one-way initial contact, the observed gap exceeded the distinct-sender expectation by 0.628 points [0.200, 1.107], with multiples of 1.50 and 2.68 in I and IV. After two-way initial contact the excess was 0.860 [0.435, 1.305].

\clearpage
\paragraph{Who could take B's place?}
We first fix how many later senders were visible at baseline, then split visible senders by whether they shared a baseline contact with F. A common contact has a direct tie in either direction to both people. Exclude A and both endpoints as third parties.

In class $V_j$ draw $k_j=|V_j\cap S_2|$ senders by Equation~\ref{eq:outside} and update eligibility. Counts can include B.

\begin{table}[!htbp]
\centering
\caption{Which senders could replace B under restrictions on prior contact?}
\label{tab:sharedcontact}
\small
\setlength{\tabcolsep}{2.1pt}
\renewcommand{\arraystretch}{1.12}
\begin{tabular*}{\linewidth}{@{\extracolsep{\fill}}lrrrrrr@{}}
\toprule
& \multicolumn{2}{c}{Expected (\%)} & Expected gap & Excess gap & \multicolumn{2}{c}{Actual / expected}\\
\cmidrule(lr){2-3}\cmidrule(lr){6-7}
What is fixed & I & IV & [95\% CI] & [95\% CI] & I & IV\\
\midrule
List length & 1.552 & 0.096 & 1.456 [1.340, 1.569] & 0.761 [0.419, 1.117] & 1.61 & 2.93\\
Also visibility & 1.609 & 0.098 & 1.511 [1.387, 1.633] & 0.706 [0.374, 1.056] & 1.55 & 2.86\\
Also common contact & 1.628 & 0.101 & 1.527 [1.394, 1.662] & 0.689 [0.370, 1.038] & 1.53 & 2.78\\
\bottomrule
\end{tabular*}
\par\smallskip
\begin{tabular*}{\linewidth}{@{\extracolsep{\fill}}lrrrrr@{}}
\toprule
& \multicolumn{2}{c}{Initial share (\%)} & Actual gap & Expected gap & Excess gap\\
\cmidrule(lr){2-3}
B at baseline & I & IV & [95\% CI] & [95\% CI] & [95\% CI]\\
\midrule
Absent & 54.79 & 49.33 & 1.486 [0.997, 2.073] & 0.866 [0.742, 1.001] & 0.620 [0.162, 1.141]\\
No shared contact & 42.41 & 50.01 & 2.363 [1.910, 2.837] & 1.636 [1.479, 1.787] & 0.727 [0.334, 1.162]\\
Shared contact & 2.80 & 0.66 & 3.452 [1.648, 5.445] & 3.226 [2.206, 4.322] & 0.227 [$-1.108$, 1.728]\\
\bottomrule
\end{tabular*}
\par\smallskip
\begin{tabular*}{\linewidth}{@{\extracolsep{\fill}}lrrrrr@{}}
\toprule
& $d_b\geq2$, $k>0$ & No place & B required & B replaceable & Returns if replaceable\\
\midrule
I & 5,481 & 1,374 & 0 & 4,107 & 452\\
II & 7,662 & 1,803 & 1 & 5,858 & 453\\
III & 17,375 & 3,954 & 2 & 13,419 & 722\\
IV & 126,761 & 21,676 & 0 & 105,085 & 1,534\\
\bottomrule
\end{tabular*}
\par\smallskip
\parbox{.99\linewidth}{\small\emph{Note.} Return requires B to answer others. Gaps are I minus IV in points. The top panel uses Table~\ref{tab:person}'s 607,102 initial ties. The middle panel uses the last draw within each class. Shares precede conditioning. The bottom panel counts unweighted ties where B addressed at least two people and F heard back.}
\end{table}

Holding visibility fixed added 0.055 points [0.008, 0.101] to the expected gap. The common-contact increment was 0.017 [$-0.020$, 0.059]. With both restrictions the gap in multiples was $-1.250$ [$-1.660$, $-0.870$]. Of 878 and 5,432 initial ties with a common contact in I and IV, 63 and 173 recurred with B also answering others.

\paragraph{When B could be replaced.}
Among 157,279 ties, 28,807 had no place in B's class and three required every candidate. Requiring $0<k_j<|V_j|$ retained 128,469 ties and 3,161 of 3,164 returns.

The retained ties held 11.15\% and 12.02\% of initial weight in I and IV, yet included all 452 and 1,534 returns. The actual gap was 8.943 [7.497, 10.407], expected 4.818, 5.838 and 6.180. The last step added 0.342 [0.204, 0.514], leaving 2.763 [1.485, 4.137] above expectation.\par Per 100 initial choices, fixing shared contact counts changed the expected gap in answering F and others by 0.0379 [0.0220, 0.0573] points on replaceable ties and $-0.0306$ [$-0.0388$, $-0.0234$] elsewhere. Together they added 0.0074 [$-0.0090$, 0.0268].

\paragraph{When another writer answered F.}
Removing 261 sole returns leaves 2,903 on 191,879 ties. Subtract the expected joint return mass at $k=1$ from both totals in $q$. The draw gave 2.737 [2.520, 2.951], leaving 1.436 [0.787, 2.119] above expectation. With both restrictions the expected gap was 2.867 [2.623, 3.108].
\paragraph{Preserving degrees as well.} For every eligible F, we fix visibility counts and split classes separately by baseline or first-follow-up shared contacts. In the latter split both visibility classes divide. One swap could change B's presence on 128,440 and 113,497 ties, including 3,161 and 3,160 returns. At least 3,156 returns moved per run.
\par Four runs (Appendix~\ref{app:writerchecks}) gave gaps of 1.620 points with degrees alone and 1.632 with visibility fixed. The splits (runs $-0.037$ to $+0.049$, $+0.042$ to $+0.125$) added 0.004 [$-0.056$, 0.070] and 0.091 [0.011, 0.179] (Monte Carlo standard errors 0.018 and 0.019). Intervals fix simulation means. On 111,021 ties admitting a swap under each rule the increments were 0.414 [0.161, 0.704] and 1.309 [0.963, 1.677].
\clearpage
\subsection{Which responders did members encounter?}
\label{app:persistence}

\paragraph{Counting writers and encounters.}
In each forum and start let $Y_b$ indicate whether outside writer $b$ sent any later reply. Weight writers equally, by appearances or by shares $a_b=\sum_{i:b\in O_i}1/|O_i|$. The last mean minus the first equals $\operatorname{Cov}(a,Y)/\bar a$ with population covariance. Weight local rates (\%) by list counts.\par\smallskip
{\small\renewcommand{\arraystretch}{1.01}
\begin{tabular*}{\linewidth}{@{\extracolsep{\fill}}lrrrrrr@{}}
\toprule
Group & Lists & Writers & On several lists & By writer & By appearance & By encounter\\
\midrule
I & 12,513 & 25,960 & 1,621 & 42.133 & 43.448 & 43.091\\
II & 15,117 & 33,141 & 2,248 & 44.319 & 45.943 & 45.687\\
III & 29,398 & 67,588 & 5,081 & 47.253 & 49.304 & 48.775\\
IV & 154,383 & 431,663 & 37,988 & 53.297 & 55.902 & 55.846\\
\bottomrule
\end{tabular*}}\par\smallskip
For any later reply, including replies to F alone, counting writers once per forum and start gave IV a lead of 11.165 points. Counting appearances gave 12.454 and splitting lists gave 12.756. The steps added 1.289 [1.047, 1.506] and 0.302 [$-0.082$, 0.675] (total 1.591 [1.127, 2.036]). Counting each writer once per forum within each Table~\ref{tab:person} stratum permits repeats across strata. With that table's weights the corresponding leads were 3.919, 3.924 and 4.024 points. The steps added 0.005 [$-0.037$, 0.047] and 0.100 [0.068, 0.133] (total 0.105 [0.053, 0.155]).
\paragraph{Comparing responder histories.}
Let $x$ denote date and F's activity bands, $z$ the list maximum, $h$ B's baseline status and $c$ B's breadth band at contact. For the full sample and each draw we alternately drop unsupported $(x,z)$ and $(x,h,c)$ cells until all retained cells cover all groups. Equation~\ref{eq:weights} counts retained $1/|O_i|$ shares.

Figure~\ref{fig:composition}\textbf{b} fixes $w_x$. The first row retains group mixes within $x$. The last assigns $w_{xhc}/\sum_{h',c'}w_{xh'c'}$ within $x$. Each middle row uses one margin, retaining the other feature's conditional mix. We update both sums under Equation~\ref{eq:outside}.

\begin{table}[!htbp]
\centering
\caption{How the mix of responders relates to participation and repeat contact}
\label{tab:initialbreadth}
\small
\renewcommand{\arraystretch}{1.03}

\begin{tabular*}{\linewidth}{@{\extracolsep{\fill}}lrrr@{}}
\toprule
Initial balance & Answered others & Answered others and F & Returned if answering others\\
\midrule
Date and F only & $-11.599$ [$-14.301$, $-8.726$] & 0.873 [0.705, 1.048] & 2.105 [1.741, 2.484]\\
Add prior activity & $-5.012$ [$-6.464$, $-3.435$] & 0.930 [0.765, 1.111] & 2.124 [1.767, 2.508]\\
Or add breadth & $-3.774$ [$-5.603$, $-1.579$] & 1.008 [0.830, 1.195] & 2.258 [1.878, 2.643]\\
\keyvalue{Add both} & $-1.845$ [$-3.129$, $-0.401$] & 1.016 [0.842, 1.206] & 2.247 [1.869, 2.651]\\
\addlinespace[4pt]
\multicolumn{4}{@{}l}{\emph{Changes in the gaps when we balance prior activity first}}\\[1pt]
Add prior activity & 6.586 [5.130, 7.986] & 0.057 [0.040, 0.081] & 0.019 [$-0.007$, 0.055]\\
Then add breadth & 3.168 [2.424, 3.872] & 0.086 [0.056, 0.119] & 0.123 [0.066, 0.191]\\
\addlinespace[4pt]
\multicolumn{4}{@{}l}{\emph{Changes in the gaps when we balance breadth first}}\\[1pt]
Add breadth & 7.825 [6.367, 9.318] & 0.134 [0.100, 0.174] & 0.154 [0.098, 0.215]\\
Then add prior activity & 1.929 [1.142, 2.616] & 0.009 [$-0.005$, 0.030] & $-0.011$ [$-0.039$, 0.033]\\
\midrule
First to last row & 9.754 [7.876, 11.578] & 0.143 [0.107, 0.189] & 0.142 [0.080, 0.221]\\
\midrule
\multicolumn{4}{@{}l}{\emph{Return among continuing responders under the distinct-sender draw}}\\[2pt]
Initial balance & Expected gap & Actual minus expected gap & Expected / actual gap (\%)\\
\midrule
Date and F only & 1.378 [1.260, 1.488] & 0.726 [0.394, 1.074] & 65.49 [56.29, 77.26]\\
Add prior activity & 1.399 [1.284, 1.509] & 0.724 [0.398, 1.084] & 65.90 [56.60, 77.81]\\
Or add breadth & 1.482 [1.365, 1.593] & 0.777 [0.429, 1.136] & 65.61 [56.80, 77.16]\\
\keyvalue{Add both} & 1.475 [1.361, 1.589] & 0.772 [0.427, 1.137] & 65.65 [56.53, 76.90]\\
\bottomrule
\end{tabular*}
\par\smallskip
\parbox{.99\linewidth}{\small\emph{Note.} I minus IV, points [95\% CI] unless marked. All rows use 605,335 initial ties. The first two outcomes use all choices. The third requires B to answer others. Changes compare gaps within each draw. From first to last, the expected gap grew 0.097 [0.072, 0.128] points and excess changed by 0.046 [$-0.007$, 0.108].}
\end{table}

The 51 profiles and 686 joint cells retain 209,788 lists (1,373 partial), 3,156 returns by continuing B and 209,440.828 units (99.737\% of Table~\ref{tab:person}'s 209,993 and 99.068\% of all 211,411). With both features balanced, 45.446\% and 47.291\% continued. Return rates were 2.525\% and 0.278\% against 1.565\% and 0.090\% expected (excess 0.960, 0.188 points, multiples 1.61, 3.09).

The widest band supplied 23.05\% initially but 42.06\% and 39.78\% of continuing weight. The 631 cells with continuing responders in all groups retained 338,386 of 340,153 continuing ties and 3,153 returns (gap 2.253 [1.876, 2.662]). Using continuing masses in Equation~\ref{eq:weights} gave 2.532\% versus 0.288\% (change $-0.008$ [$-0.053$, 0.059]).

\clearpage
\paragraph{Breadth without balancing prior activity.}
This comparison retains 607,102 ties with $(x,z)$ and $(x,c)$ support. Balancing $x$ and then $c$ to $w_{xc}/\sum_j w_{xj}$ moved the activity gap from $-11.617$ to $-3.788$ points (change 7.829 [6.354, 9.274]). Restricting to Table~\ref{tab:initialbreadth}'s ties at fixed weights gave $-11.600$ and $-3.770$. Refitting gave $-11.599$ and $-3.779$. Table~\ref{tab:initialbreadth} uses the joint target's breadth margin.
Rates below are percentages. The first two shares align $x$ alone. Activity and return use balanced breadth. Return requires activity. Counts in the last two columns are unweighted.
\par\smallskip
\noindent\begin{minipage}{\linewidth}\small
\setlength{\tabcolsep}{2pt}
\renewcommand{\arraystretch}{1.06}
\begin{tabular*}{\linewidth}{@{\extracolsep{\fill}}lrrrrrrrrr@{}}
\toprule
Other & \multicolumn{2}{c}{Initial share} & Balanced & \multicolumn{2}{c}{Activity} & \multicolumn{2}{c}{Return} & \multicolumn{2}{c}{Returns / active ties}\\
\cmidrule(lr){2-3}\cmidrule(lr){5-6}\cmidrule(lr){7-8}\cmidrule(lr){9-10}
addressees & I & IV & share & I & IV & I & IV & I & IV\\
\midrule
0 & 28.05 & 20.89 & 26.36 & 17.81 & 20.57 & 0.693 & 0.077 & 16 / 1,424 & 22 / 21,540\\
1 & 16.38 & 13.04 & 15.86 & 27.92 & 33.51 & 0.940 & 0.147 & 18 / 1,314 & 34 / 21,444\\
2--3 & 19.03 & 15.35 & 18.24 & 39.82 & 46.88 & 1.741 & 0.131 & 43 / 2,234 & 60 / 35,425\\
4--7 & 16.85 & 15.31 & 16.57 & 58.18 & 63.32 & 1.823 & 0.177 & 74 / 2,830 & 116 / 47,688\\
$\geq8$ & 19.70 & 35.40 & 22.97 & 82.72 & 82.86 & 3.999 & 0.477 & 301 / 4,857 & 1,302 / 147,138\\
\bottomrule
\end{tabular*}\end{minipage}\par\smallskip

The top band supplied 42.20\% and 38.99\% of continuing weight in I and IV. It contributed 1.502 [1.212, 1.804] of 2.252 points observed and 1.073 of 1.480 expected.

\paragraph{How many people did B answer later?}
Among continuing responders, let $d$ be the share with at least two later addressees and $r$ the return rate among them. Only these responders can answer both F and someone else. The return rate is $dr$. Low and high denote zero and at least eight other addressees at initial contact, using the five-band weights above. The final comparison includes B replying only to F in both numerator and denominator.
\par\smallskip
\noindent\begin{minipage}{\linewidth}\small
\setlength{\tabcolsep}{2pt}
\renewcommand{\arraystretch}{1.10}
\begin{tabular*}{\linewidth}{@{\extracolsep{\fill}}lrrrrrrrr@{}}
\toprule
& \multicolumn{2}{c}{At least two, $d$ (\%)} & \multicolumn{2}{c}{Return, $r$ (\%)} & \multicolumn{2}{c}{Return, $dr$ (\%)} & \multicolumn{2}{c}{Return if sending (\%)}\\
\cmidrule(lr){2-3}\cmidrule(lr){4-5}\cmidrule(lr){6-7}\cmidrule(lr){8-9}
Group & Low & High & Low & High & Low & High & Low & High\\
\midrule
I & 41.41 & 93.00 & 1.674 & 4.301 & 0.693 & 3.999 & 1.578 & 4.084\\
II & 44.07 & 91.98 & 0.741 & 2.876 & 0.327 & 2.645 & 1.296 & 2.651\\
III & 45.04 & 92.67 & 1.225 & 1.862 & 0.552 & 1.726 & 1.063 & 1.788\\
IV & 45.80 & 93.08 & 0.169 & 0.512 & 0.077 & 0.477 & 0.301 & 0.482\\
\bottomrule
\end{tabular*}\par\smallskip
\begin{tabular*}{\linewidth}{@{\extracolsep{\fill}}lrrrr@{}}
\toprule
High minus low & Return gap & At least two, $\bar r\,\Delta d$ & Within, $\bar d\,\Delta r$ & If sending\\
\midrule
I & 3.306 [2.464, 4.099] & 1.541 [1.203, 1.939] & 1.765 [0.768, 2.617] & 2.506 [1.521, 3.447]\\
II & 2.319 [1.767, 2.859] & 0.867 [0.683, 1.075] & 1.452 [0.872, 1.986] & 1.355 [0.545, 2.172]\\
III & 1.174 [0.748, 1.570] & 0.735 [0.549, 0.941] & 0.439 [$-0.127$, 0.942] & 0.725 [0.124, 1.256]\\
IV & 0.399 [0.304, 0.517] & 0.161 [0.126, 0.208] & 0.238 [0.141, 0.343] & 0.181 [0.031, 0.336]\\
\bottomrule
\end{tabular*}
\end{minipage}
\par\smallskip
Here $\Delta$ is high minus low and bars denote two-band means. The two middle columns sum to the return gap, in points [95\% CI]. In III the interval for the contribution from including F among several addressees spans zero.

\paragraph{Comparing similar recipients.}
Within each group take the five-band breadth weights. For profile $x$ with continuing weights $L,H>0$ at zero and at least eight other addressees, weight both bands by $LH/(L+H)$. This retains 51 profiles except in II (50, or 99.91\% of high-band weight). Multiples use the bands' own profiles and distinct-sender expectations before this additional alignment.

\noindent\begin{minipage}{\linewidth}\small
\renewcommand{\arraystretch}{1.10}
\begin{tabular*}{\linewidth}{@{\extracolsep{\fill}}lrrrrrr@{}}
\toprule
& \multicolumn{3}{c}{Return at a common recipient mix (\%)} & \multicolumn{3}{c}{Actual / expected at own mix}\\
\cmidrule(lr){2-4}\cmidrule(lr){5-7}
Group & Low & High & High minus low [95\% CI] & Low & High & High minus low [95\% CI]\\
\midrule
I & 0.689 & 3.932 & 3.243 [2.368, 4.072] & 1.917 & 1.469 & $-0.447$ [$-2.041$, 0.745]\\
II & 0.320 & 2.464 & 2.144 [1.590, 2.696] & 2.043 & 1.617 & $-0.426$ [$-2.320$, 1.134]\\
III & 0.558 & 1.674 & 1.116 [0.675, 1.511] & 5.607 & 1.689 & $-3.918$ [$-7.791$, $-0.690$]\\
IV & 0.078 & 0.459 & 0.381 [0.289, 0.498] & 5.423 & 2.492 & $-2.931$ [$-7.291$, 0.203]\\
\bottomrule
\end{tabular*}\end{minipage}\par\smallskip
Lists can contribute to both bands. Low-band returns numbered 16, 6, 17 and 22. Before alignment, the high-minus-low gaps exceeded expectation by 0.946 points [0.140, 1.690] in I and 0.222 [0.145, 0.309] in IV. Multiples were lower in the top band in all four groups, with only the interval for III wholly below zero.
\par With Table~\ref{tab:person}'s weights, B initially answered F alone in 26.33\% of choices in I and 25.97\% in IV. Continuation rates were 17.89\% and 20.18\% for these writers, 54.75\% and 59.33\% for the rest.
\clearpage
\paragraph{Alternative measures of prior participation.}\label{app:fine}
Splitting baseline senders by addressees (1, 2--3, 4--7, $\geq8$) gave six states on 599,357 ties (3,142 returns, 98.67\% of Table~\ref{tab:person}'s weight). Balancing $x$, then $h$, then $c$ gave activity gaps of $-11.568$, $-3.176$ and $-1.524$ points. Breadth added 1.652 [1.122, 2.107]. Return gaps were 2.123, 2.253 and 2.309 (last change 0.0564 [0.0005, 0.1260]). A binary split by sending (606,294 ties) gave $-11.615$, $-4.836$, $-1.679$ for activity and 2.103, 2.117, 2.243 for return.

On 607,102 ties in five bands, the conditional gap rose from 2.102 to 2.252 (change 0.150 [0.095, 0.210]), expectation by 0.102 [0.077, 0.129] and excess by 0.047 [0.004, 0.094]. Splitting at 16, 32 and 64 kept 603,220 ties and 3,125 returns. Activity and return gaps changed by 8.063 [6.330, 9.306] and 0.255 [0.144, 0.314]. Replacing $z$ with $c$ in the main adjustment changes the profile mix and shifts the activity gap from $-4.119$ to $-3.790$ (0.329 [0.047, 0.667]).
Dropping bands above seven at fixed eight-band weights shifts activity and return gaps by 1.221 and 0.007 points.
\par The initial mix of replying to F alone or also to others contributed 0.139 points [$-0.024$, 0.323] to IV's 4.119-point continuation lead. Within-type contributions were 0.601 [0.177, 1.001] and 3.380 [1.510, 4.959].

\subsection{Which pairs met again in two later periods?}
\label{app:windows}
For March and June (Table~\ref{tab:pairedflow}), weeks 1--4 begin at the end of the first list's four-week window. Weeks 5--8 coincide with the next baseline. Each window uses its own degrees and list lengths with the original shares.

\begin{table}[!htbp]
\centering
\caption{Which previous partners supplied the returns in each period?}
\label{tab:pairedflow}
\small
\setlength{\tabcolsep}{2.5pt}
\renewcommand{\arraystretch}{1.08}
\begin{tabular*}{.98\linewidth}{@{\extracolsep{\fill}}lrrrrrr@{}}
\toprule
& & Initial & \multicolumn{2}{c}{Return ties} & \multicolumn{2}{c}{Contribution (points)}\\
\cmidrule(lr){4-5}\cmidrule(lr){6-7}
B answered others & Pairs & weight & Early & Later & Early & Later\\
\midrule
Both periods & 169,840 & 54,113.59 & 1,864 & 1,167 & 0.523 & 0.402\\
Early only & 56,695 & 19,344.73 & 251 & 0 & 0.101 & 0\\
Later only & 33,874 & 11,573.24 & 0 & 37 & 0 & 0.016\\
Neither & 145,269 & 53,453.44 & 0 & 0 & 0 & 0\\
\midrule
All & 405,678 & 138,485 & 2,115 & 1,204 & 0.624 & 0.418\\
\bottomrule
\end{tabular*}
\par\smallskip
\parbox{.98\linewidth}{\small\emph{Note.} Raw pairs count B-to-F ties by forum and start. Returns require B to answer F and others. Contributions divide each row's return weight by all weight with B answering others in that period.}
\end{table}

Writers answering others both times supplied 83.86\% of weighted early and 96.10\% of later returns. On the 148 shared strata, 167,155 such ties gave standardized return gaps (I minus IV) of 2.742 and 2.536 points, a change of $-0.205$ [$-0.874$, 0.490].

\paragraph{Fixed pairs.} Requiring at least two addressees per period retained 131,481 pairs with 41,376.42 initial units. Shared strata retained 129,554 pairs, 1,764 of 1,770 early and 1,127 of 1,130 later returns.

Of 137,585 observations in 148 strata, 65,933 supplied fixed pairs. Each draw rebuilt support before restriction. Returns were early only in 1,532 pairs, later only in 895, in both periods in 232 and in neither in 126,895.

B returned twice in 57 of 4,439 pairs in I and 91 of 105,558 in IV. The raw rates were 1.284\% and 0.086\% (gap 1.198 points). Standardized rates were 0.7450\% and 0.0235\% (gap 0.721 points [0.442, 1.026]).
Early-only and later-only gaps of 2.803 [2.168, 3.446] and 2.694 [2.091, 3.388] accounted for 79.53\% [72.24, 86.27] and 78.87\% [70.64, 86.41] of the corresponding gaps in Table~\ref{tab:pairedwindows}, both positive in all draws.

With and without early return, later rates in I were 18.942\% and 3.017\% (8.540\% and 1.882\% expected under Equation~\ref{eq:outside}). In IV they were 5.752\% and 0.206\% (1.871\% and 0.126\% expected). Within-group differences were 15.924 and 5.546 points observed, 6.658 and 1.745 expected. Keeping early returns fixed gave 0.3359\% and 0.00765\% for double returns. Averaging the product of each pair's two $u_b$ values gave 0.210\% and 0.0044\% (excess gap 0.516 [0.251, 0.797], or 1.746 [0.848, 2.724] given two nonempty lists). Appendix~\ref{app:lists} gives both splits.

\paragraph{Who heard back only early?}
In IV, F heard back only early in 20,255 pairs (18.68\% of weight) and twice in 41,124 (23.84\%). Early returns were 0.933\% and 0.984\% (gap $-0.051$ [$-0.360$, 0.237]), against 0.278\% and 0.487\% expected. In I the corresponding 800 and 1,815 pairs had 5.590\% and 9.876\% (4.004\% and 6.249\% expected).
Early receipt alone in IV supplied 167 of 871 early returns (19.17\%, equal lists 37.65\%, standardized 42.64\%, expected 30.95\%). With several early responders the multiples were 2.77 for early receipt alone and 1.92 for receipt twice (gap 0.856 [0.081, 1.763]).
For F with several responders both times, IV's multiple changed by $+0.041$ [$-0.340$, 0.437].

\clearpage
\begin{table}[!htbp]
\centering
\caption{Repeat contact in the two four-week windows following the first list}
\label{tab:pairedwindows}
\small
\setlength{\tabcolsep}{2pt}
\renewcommand{\arraystretch}{1.05}
\begin{tabular*}{\linewidth}{@{\extracolsep{\fill}}lrrrrrrr@{}}
\toprule
& & \multicolumn{3}{c}{Weeks 1--4} & \multicolumn{3}{c}{Weeks 5--8}\\
\cmidrule(lr){3-5}\cmidrule(lr){6-8}
Accounts & Pairs & Actual & Expected & Ratio & Actual & Expected & Ratio\\
\midrule
\multicolumn{8}{@{}l}{\emph{Responders who answered others in the period shown}}\\
$\leq416$ & 8,907/7,807 & 2.557 & 1.587 & 1.611 & 2.266 & 1.356 & 1.670\\
417--730 & 11,721/10,377 & 1.466 & 0.902 & 1.626 & 1.116 & 0.768 & 1.453\\
731--1,680 & 24,246/21,379 & 1.150 & 0.569 & 2.021 & 0.733 & 0.516 & 1.422\\
$>1{,}680$ & 177,939/160,679 & 0.279 & 0.098 & 2.853 & 0.152 & 0.082 & 1.864\\
\addlinespace
\multicolumn{8}{@{}l}{\emph{Same pairs, B addressed at least two people in each period}}\\
$\leq416$ & 4,439 & 3.933 & 2.576 & 1.527 & 3.643 & 2.144 & 1.699\\
417--730 & 6,236 & 2.182 & 1.484 & 1.470 & 1.825 & 1.218 & 1.498\\
731--1,680 & 13,321 & 1.727 & 0.971 & 1.778 & 1.208 & 0.832 & 1.452\\
$>1{,}680$ & 105,558 & 0.409 & 0.168 & 2.432 & 0.228 & 0.133 & 1.718\\
\addlinespace
\multicolumn{8}{@{}l}{\emph{Of these pairs, F received replies in both periods}}\\
$\leq416$ & 1,815 & 9.876 & 6.249 & 1.580 & 9.612 & 5.769 & 1.666\\
417--730 & 2,459 & 5.323 & 3.709 & 1.435 & 4.949 & 3.242 & 1.526\\
731--1,680 & 5,153 & 4.094 & 2.448 & 1.673 & 3.048 & 2.276 & 1.339\\
$>1{,}680$ & 41,124 & 0.984 & 0.487 & 2.020 & 0.727 & 0.419 & 1.735\\
\addlinespace
\multicolumn{8}{@{}l}{\emph{Of these pairs, at least two people replied to F in each period}}\\
$\leq416$ & 1,144 & 11.998 & 8.488 & 1.414 & 13.448 & 7.523 & 1.788\\
417--730 & 1,638 & 6.710 & 4.957 & 1.354 & 5.715 & 4.325 & 1.321\\
731--1,680 & 3,317 & 5.883 & 3.414 & 1.723 & 4.161 & 3.157 & 1.318\\
$>1{,}680$ & 28,003 & 1.157 & 0.676 & 1.712 & 1.034 & 0.589 & 1.754\\
\bottomrule
\end{tabular*}
\par\smallskip
\begin{tabular*}{.98\linewidth}{@{\extracolsep{\fill}}lrrr@{}}
\toprule
Smallest minus largest & Weeks 1--4 [95\% CI] & Weeks 5--8 [95\% CI] & Change [95\% CI]\\
\midrule
\multicolumn{4}{@{}l}{\emph{Eligibility set separately in each period}}\\
Actual return & 2.279 [1.836, 2.733] & 2.113 [1.693, 2.559] & $-0.165$ [$-0.703$, 0.387]\\
Expected return & 1.490 [1.360, 1.619] & 1.275 [1.138, 1.408] & $-0.215$ [$-0.340$, $-0.096$]\\
Actual minus expected & 0.789 [0.403, 1.227] & 0.839 [0.496, 1.245] & 0.050 [$-0.458$, 0.576]\\
Actual / expected & $-1.242$ [$-1.765$, $-0.735$] & $-0.193$ [$-0.588$, 0.183] & 1.049 [0.489, 1.642]\\
\addlinespace
\multicolumn{4}{@{}l}{\emph{Same pairs in both periods}}\\
Actual return & 3.524 [2.789, 4.282] & 3.415 [2.730, 4.136] & $-0.109$ [$-1.016$, 0.816]\\
Expected return & 2.408 [2.190, 2.623] & 2.011 [1.794, 2.223] & $-0.396$ [$-0.591$, $-0.197$]\\
Actual minus expected & 1.117 [0.456, 1.818] & 1.404 [0.828, 2.046] & 0.287 [$-0.561$, 1.159]\\
Actual / expected & $-0.905$ [$-1.360$, $-0.490$] & $-0.019$ [$-0.402$, 0.355] & 0.886 [0.357, 1.436]\\
\addlinespace
\multicolumn{4}{@{}l}{\emph{Same pairs with replies to F in both periods}}\\
Actual return & 8.892 [6.765, 11.088] & 8.885 [6.862, 11.038] & $-0.007$ [$-2.491$, 2.763]\\
Expected return & 5.763 [5.210, 6.337] & 5.350 [4.779, 5.956] & $-0.412$ [$-0.896$, 0.107]\\
Actual minus expected & 3.130 [1.146, 5.171] & 3.535 [1.800, 5.427] & 0.405 [$-1.939$, 2.920]\\
Actual / expected & $-0.440$ [$-0.876$, $-0.036$] & $-0.069$ [$-0.481$, 0.350] & 0.371 [$-0.155$, 0.942]\\
\addlinespace
\multicolumn{4}{@{}l}{\emph{Same pairs with at least two responders to F in each period}}\\
Actual return & 10.841 [8.246, 13.492] & 12.414 [9.378, 15.652] & 1.574 [$-1.760$, 5.282]\\
Expected return & 7.812 [6.972, 8.645] & 6.934 [6.096, 7.783] & $-0.878$ [$-1.572$, $-0.183$]\\
Actual minus expected & 3.029 [0.590, 5.559] & 5.481 [2.822, 8.369] & 2.452 [$-0.775$, 5.906]\\
Actual / expected & $-0.299$ [$-0.687$, 0.081] & 0.034 [$-0.428$, 0.494] & 0.333 [$-0.242$, 0.889]\\
\bottomrule
\end{tabular*}
\par\smallskip
\parbox{.98\linewidth}{\small\emph{Note.} Pairs are unweighted counts on shared support. The first panel counts early and later pairs separately (222,813 and 200,242). Standardized rates are percentages. Changes subtract early gaps from later ones, in points except for ratios. Expectations draw distinct senders.}
\end{table}

With two nonempty lists, 50,551 pairs supplied 1,398 early and 967 later returns. Requiring several responders both times retained 34,102 pairs from 11,398 observations with 1,196 and 841 returns. Successive reductions in the narrowing of the ratio gap were 0.515 [0.150, 0.938] and 0.038 [$-0.347$, 0.409], together 0.554 [0.084, 1.056].

The 63 of 148 strata with all groups in the last subset held 94.21\%, 94.97\%, 91.59\% and 90.54\% of its weight in I--IV. Restricting original weights gave changes of 0.782, 0.467 and 0.459, reductions of 0.315 [$-0.077$, 0.674] and 0.008 [$-0.356$, 0.406]. Each resample rebuilt support (central 95\%, 45--54 strata).

\clearpage
\begingroup
\setlength{\parskip}{3.25pt}
\subsection{Which comparisons change the interpretation?}
\label{app:sensitivity}

\paragraph{A continuing original responder.}
Alongside the 211,411 pause encounters we identified 343,632 where A answered others. We excluded 1,294 baseline occasions where A subsequently answered F alone. F's first-follow-up counts exclude A, as do both lists. B answering A counts as answering someone besides F. Applying Equation~\ref{eq:weights} to all eight groups retained 215 of 290 strata, with 2,583 of 2,597 and 5,681 of 5,705 lists with an outside return. We divide the weighted joint rate by the weighted continuation rate for the same preselected B.

\begin{table}[!htbp]
\centering
\caption{Size gaps for one writer and for the list when the original responder continued or paused}
\label{tab:pausesize}
\small
\renewcommand{\arraystretch}{1.02}
\begin{tabular*}{.98\linewidth}{@{\extracolsep{\fill}}lrrr@{}}
\toprule
Outcome & A paused & A continued & Difference [95\% CI]\\
\midrule
\multicolumn{4}{@{}l}{\emph{One preselected B, aligned on first follow-up}}\\
B answered others & $-4.058$ & $-4.258$ & 0.200 [$-1.305$, 1.810]\\
B answered F and others & 1.095 & 1.305 & $-0.209$ [$-0.455$, 0.041]\\
Returned if answering others & 2.348 & 2.522 & $-0.174$ [$-0.672$, 0.325]\\
\addlinespace
\multicolumn{4}{@{}l}{\emph{Return by any earlier outside responder}}\\
Observed activity & 2.37 & 3.39 & $-1.02$ [$-1.57$, $-0.47$]\\
Aligned on first follow-up & 3.485 & 3.410 & 0.075 [$-0.442$, 0.592]\\
Also aligned on baseline & 3.86 & 3.16 & 0.69 [$-0.44$, 1.49]\\
\addlinespace
\multicolumn{4}{@{}l}{\emph{Return by anyone on the first list, excluding A}}\\
Aligned on first follow-up & 4.00 & 4.72 & $-0.72$ [$-1.28$, $-0.12$]\\
Also aligned on baseline & 4.36 & 3.75 & 0.61 [$-0.66$, 1.32]\\
\bottomrule
\end{tabular*}
\par\smallskip
\parbox{.98\linewidth}{\small\emph{Note.} Gaps are I minus IV in points. The last column subtracts the continued gap from the pause gap. Raw, first-follow-up and further baseline comparisons use 211,411 and 343,632 lists, 209,800 and 341,271, and 90,540 and 144,535, respectively.}
\end{table}

The first-follow-up comparison retained 3,163 and 7,800 joint returns on 605,495 and 1,113,367 initial ties. Before alignment the conditional gaps were 2.043 and 2.569 (difference $-0.525$ [$-1.019$, $-0.035$]). Further balancing F's baseline sending, F replying to A and A's incoming and outgoing counts (excluding F from the latter) kept only 1,483 of 22,250 strata. The full-list gaps changed order. Conditional return gaps for one B were 2.708 and 2.491 (difference 0.217 [$-0.796$, 1.104]). The interval for the pause group's continuation gap now included zero ($-2.890$ [$-5.081$, 0.185]).
\par We next split continuing A by whether A also answered F in the first follow-up. Balancing all twelve groups on first-follow-up activity left 113 strata. The conditional gap was 3.714 points when A paused (185,733 lists), 3.911 when A answered others alone (305,222) and 6.568 when A answered others and F (3,912 of 4,328). The last exceeded the middle by 2.657 [0.488, 5.349]. The small last group met B while still in direct contact with A. These comparisons do not identify an effect of A's pause.

\paragraph{Inside group IV.}
The ten highest-weight forums in each group held 3.40\%, 4.78\%, 4.93\% and 31.56\% of their group's initial weight. Splitting IV at 3,388 accounts retained 218 shared strata (209,969 lists). Four-group weights on this support gave IV rates of 49.169\% continuing and 0.281\% returning given continuation. At or below the median (247 forums, 25,944 lists) and above it (200 forums, 127,173 lists), 46.817\% and 49.693\% continued. Conditional returns were 0.672\% and 0.214\%. Upper-minus-lower gaps were 2.876 points [0.286, 5.273] and $-0.457$ [$-0.567$, $-0.349$].
\par Removing all ten highest-weight forums in IV left 381 forums in that group and 102,836 lists with 1,391 joint returns (68.44\% of IV's original weight retained). The continuation and conditional return gaps were $-2.851$ [$-4.462$, $-1.262$] and 2.132 [1.757, 2.524] points. The change in the latter was $-0.084$ [$-0.137$, $-0.035$]. The ten forums were selected once, then omitted in each paired resample.
\paragraph{Repeated accounts.}
Of 157,404 recipients, 34,143 entered repeatedly and 32,358 in multiple forums (84,564 cases). Splitting one unit per recipient across all their encounters before standardization gave gaps of $-4.278$ points for continuation and 2.167 for conditional return. The gap for any B returning was 3.01. Linearizing on fixed support and clustering by F and forum less their intersection \citep{cameron2011} gave intervals [2.63, 3.39] for that gap and [$-0.65$, 1.79] for hearing only from different people.

Omitting one forum at a time gave gaps of 2.98 to 3.03 for any outside return. Finer bands for breadth and outside list length retained 2,154 of 2,585 returns. The original and finer weights gave 2.86 and 2.96 points on this subset.
\par On 607,102 initial ties the 7.829-point change when balancing breadth after F's activity comprised 4.446 [3.632, 5.274] with no reply to F, 3.251 [2.617, 3.906] with only others and 0.132 [0.098, 0.169] with B.

\clearpage
\paragraph{The same responder on many lists.}
Of 333,001 outside writers, 93,234 appeared in several forums. They supplied 44.38\%, 47.46\%, 48.95\%, 56.72\% of initial weight and 51.34\%, 54.86\%, 54.11\%, 58.93\% of return weight among continuing responders in I--IV.

For Table~\ref{tab:person}, ``Either role and forum'' counts pairs sharing a forum or an account in either role once.

\noindent\begin{minipage}{\linewidth}\small
\renewcommand{\arraystretch}{1.12}
\begin{tabular*}{\linewidth}{@{\extracolsep{\fill}}lrr@{}}
\toprule
Interval or range, I minus IV (points) & B answered others & B returned if answering others\\
\midrule
F and forum & [$-6.116$, $-2.122$] & [1.850, 2.583]\\
B and forum & [$-6.118$, $-2.120$] & [1.851, 2.582]\\
Either role and forum & [$-6.117$, $-2.121$] & [1.851, 2.582]\\
\midrule
Omit top 0.1\% of B by group weight & $-3.864$ & 2.191\\
Omit one forum at a time & $-4.576$ to $-3.726$ & 2.157 to 2.229\\
\bottomrule
\end{tabular*}\end{minipage}\par\smallskip
The last check gave differences in actual-to-expected ratios of $-1.353$ to $-1.245$.

\paragraph{When F went unanswered.}
Of 341,153 ties with B answering others in Figure~\ref{fig:selected}\textbf{a}, 149,013 had no reply to F. Of the 4.644-point IV-minus-I gap on all choices, F sending no replies contributed 2.420 [1.510, 3.343] and F still writing 2.223 [1.561, 2.818]. Replies from F beyond $S_1$ contributed 2.319 [1.654, 2.911], or 2.318 [1.654, 2.911] excluding A too. Replies confined to $S_1$ offset 0.095 [0.042, 0.156].

With whole lists, F wrote and at least one B continued on 78,163 occasions (77,578 on support). F went unanswered on 16,758. Requiring F to write beyond A and $S_1$ retained 77,906 before restricting support, with standardized unanswered rates of 16.28\% and 24.03\% (gap $-7.75$ points [$-9.43$, $-5.99$]).

Before adjustment, 3,810 of 12,513 lists in I and 61,613 of 154,383 in IV had a continuing B and F unanswered. With a reply to F the counts were 3,469 and 51,614. The IV-minus-I contributions were 9.46 and 5.71 points. Conditioning separately on no reply and receipt gave differences of 16.82 and 12.70.
Let $E$ mean at least one B answered others and $H$ that F heard back. Stratum means of $P(E,H)-P(E)P(H)$ averaged 0.49 and 0.50 points (gap $-0.013$ [$-0.365$, 0.349]). Matching each list to another F's receipt within forum, period and activity band gives $(n_E n_H-n_{EH})/[n(n-1)]$ for $n>1$. On 156,386 observations in 120 strata, excesses changed from $+0.555,+0.498$ (gap 0.057 [$-0.554$, 0.681]) to $-0.262,+0.181$ (gap $-0.443$ [$-1.237$, 0.397]). I retained 3,220 observations and 78 returns.

\paragraph{How the whole list changes the reference.}
The 3.011-point gap for any returning B splits into 0.081, 0.258, 0.261 and 2.411 points for one/one, one/several, several/one and several/several responders in $S_1$ and $S_2$. Of the gap, 2.781 involved B answering others. Distinct senders reproduced 2.120 and fixed degrees 2.341. Excesses were 0.890 [0.567, 1.200] and 0.669 [0.353, 0.978].

At least one B wrote and F heard back in 29.39\% and 27.20\% of cases. Given both, 12.00\% and 1.90\% included a return. The components contributed 0.15 and 2.86 points.

Of 2,597 lists with an outside return, 1,535 included a two-way exchange with a returning B in that window (I 64.25\%, IV 55.26\%, gap 8.99 [2.77, 14.83]). Among preselected B answering F and others the shares were 58.77\% and 51.90\% (gap 6.87 [$-1.12$, 14.70]).
Across 138,485 lists observed twice, any B returned 1,709 times early and 1,012 later, including replies to F alone. The gap fell from 3.125 to 2.402 points (change $-0.724$ [$-1.224$, $-0.242$]). Excess changed by $-0.125$ [$-0.582$, 0.328].

In 2,148 of 2,597 outside returns a continuing B returned and someone absent from $S_1$ also replied to F. Count each list once. This combination was more frequent than expected across all lists (1.016\% versus 0.614\%) but less frequent among returns (82.71\% versus 91.58\%, difference $-8.87$ points [$-10.39$, $-7.28$]). Let $L=V\cap S_1$ and $G$ contain outside responders with $d_b\geq2$. The probability is $1-[E_k(V\setminus G)+E_k(L)-E_k(L\setminus G)]/E_k(V)$. Dividing by $\pi_O$ and averaging over the 2,597 actual return occasions gave 84.40\%, leaving a 1.69-point shortfall [1.01, 2.38].

\paragraph{When the list narrowed to one.}
For Figure~\ref{fig:contract}, draw one responder in proportion to outgoing degree. Across 18,291 contractions the probability B returned and answered others is the sum of degrees in $G$ divided by the sum in $V$, averaged across lists. The expected count was 73.98 against 206 observed (excess 0.722 points [0.561, 0.893]). On the 249 actual return occasions we use $V\cap O$ in the denominator. Expected and observed shares were 87.51\% and 82.73\% (difference $-4.783$ points [$-8.157$, $-1.773$]). In 58 cases only one B was active. All choices gave the same answer in 167 cases. In the other 82, spanning 77 forums, the expected count was 74.91 against 63 observed.

Requiring B to address nine or more people both times, including F under assignment, left 90 cases with no qualifying candidate, 38 with all qualifying and 121 with both kinds. The observed share was 46.18\% versus 55.75\% expected (difference $-9.57$ points [$-13.96$, $-5.37$]).

\clearpage
\endgroup
\subsection{How do writers, settings and comparison pools enter the analysis?}
\label{app:writerchecks}
\setcounter{figure}{0}
\renewcommand{\thefigure}{A\arabic{figure}}
\renewcommand{\theHfigure}{appendix.\arabic{figure}}
\paragraph{Writers with several earlier recipients.}
Figure~\ref{fig:sharedwriters}\textbf{c--d} counts writers before restricting to shared strata. Of 46,938 observations with multiple eligible recipients, 34,287 later reached at least two people. In 285 the number of later addressees was too small to reach all earlier recipients. Among the other 34,002, 1,128 of 1,149 who returned reached just a subset (98.17\% [97.43, 98.91]). In 13,796 cases at least two earlier recipients had replies from someone else. We counted returns to those recipients alone in panel \textbf{d}.
\par With Table~\ref{tab:person}'s weights, writers on multiple lists held 13.36\% and 14.71\% of initial weight in I and IV, but 28.08\% and 40.56\% of joint return weight. They contributed 0.587 points [0.411, 0.772] of the 2.217-point conditional gap. Those on a single list contributed 1.629 [1.311, 1.947]. Each contribution uses all continuing choices in its group.
\par
\begin{figure}[!htbp]
\centering
\def\panelletters{}
\includegraphics[width=\linewidth]{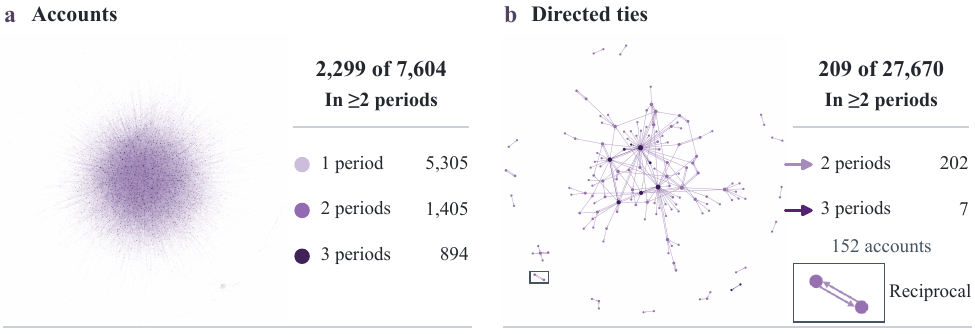}
\caption{\textbf{Accounts and directed ties in another forum.} Across three four-week periods, \textbf{a} counts senders and recipients, even those who only received replies. Panel \textbf{b} shows 152 accounts on ties repeated in the same direction, including across nonconsecutive periods. The seven darkest arrows span all three periods. Their ten endpoints are dark. Arrows point to recipients. The boxes show one reciprocal pair. Positions are independent across panels. Node size follows degree.}
\label{fig:network}
\end{figure}

 As a separate check, 8,575 writers appeared in both I and IV. Among the 3,415 who continued in both, we used equal writer weights and kept the original list shares within each writer and group. Return rates were 2.75\% and 0.49\%. This selected comparison allows different forums and recipients.
\paragraph{A separate forum.}
We chose one of 1,022 study baselines above 1,680 accounts before identifying encounters, minimizing squared proportional distances from the two medians for baseline accounts and directed ties. Across three periods, 2,299 of 7,604 accounts and 209 of 27,670 ordered pairs recurred. Gephi's ForceAtlas2 laid out the networks independently \citep{jacomy2014} (Figure~\ref{fig:network}).

\paragraph{Targeted swaps.}
We ran four chains with eight warm-up and eight recorded sweeps. Each sweep adds one proposal per focal receiving slot to $m$ uniform proposals. Each slot keeps its class. We draw uniformly among outgoing edge ends, using all ends for degrees alone, the required visibility class when fixed, and within it only senders sharing a contact if one is required. For a slot requiring no common contact, we draw from the visibility class and reject shared contacts. We swap the two senders only if both slots retain their classes and no loop or duplicate results. The fixed pool contains the end needed for the reverse swap, with the same proposal probability. This does not establish mixing.
\paragraph{A different direction on MathOverflow.}
At six four-week starts in 2016--2017 a focal writer addressed a partner on just one page, where both were active. Answers point to the question author and comments to the author of the post. We excluded prior-window ties in either direction and current reverse ties. The outcome was a reverse reply on another page in the next four weeks. We matched writers unconnected to the focal writer during the prior and current windows on prior sending and current outgoing event count (0, 1, 2--3 or 4 and above). Of 8,054 site-wide comparisons, 1,889 also had alternatives active on the original page (722 focal accounts, 28 cross-page returns). The observed rate was 1.482\%. Averaging alternatives within each of these 1,889 cases gave 0.433\% site-wide and 1.340\% on the same page. The gap was 1.049 points [0.521, 1.629] with site-wide alternatives and 0.143 [$-0.540$, 0.855] on the same page. The reduction was 0.907 [0.540, 1.311] in 4,000 paired resamples of focal accounts.

\clearpage
\subsection{How far back can we see, and whose encounters remain comparable?}
\label{app:history}
\paragraph{Earlier exchanges.}
We kept the original choices. A direct reply in either direction between F and B in this forum indicates prior contact. The initial rule already excludes such replies in the preceding eight weeks. Looking back four weeks further found 1,570 of 607,102 pairs with an older tie. On 1,413 of these ties B answered others, and on 115 B answered both F and others.

\begin{table}[!htbp]
\centering
\caption{How much of the return gap came from pairs with an earlier direct exchange?}
\label{tab:history}
\small
\renewcommand{\arraystretch}{1.14}
\begin{tabular*}{\linewidth}{@{\extracolsep{\fill}}lrrrrr@{}}
\toprule
& \multicolumn{2}{c}{Earlier tie (\%)} & \multicolumn{3}{c}{Contribution to return gap (points)}\\
\cmidrule(lr){2-3}\cmidrule(lr){4-6}
Starts and total lookback & I & IV & Earlier tie [95\% CI] & No tie seen [95\% CI] & Total\\
\midrule
All three, 12 weeks & 1.714 & 0.144 & 0.176 [0.099, 0.269] & 2.041 [1.687, 2.406] & 2.217\\
June and September, 12 weeks & 1.770 & 0.151 & 0.086 [0.037, 0.143] & 1.996 [1.605, 2.434] & 2.082\\
June and September, 24 weeks & 4.583 & 0.442 & 0.196 [0.121, 0.288] & 1.886 [1.480, 2.314] & 2.082\\
\bottomrule
\end{tabular*}
\par\smallskip
\parbox{\linewidth}{\small\emph{Note.} Both shares and return contributions use all continuing choices in the corresponding group. Each contribution subtracts IV from I. The last two rows follow the same 414,677 initial ties on 142,370 lists in 143 strata.}
\end{table}

In the last two rows B answered others on 234,292 ties. Of these, 2,786 had an earlier exchange in 24 weeks, including 167 of 2,102 returns. Restricting the denominator to choices with no such exchange gave a gap of 1.987 points [1.566, 2.435]. Earlier exchanges outside the forum and replies missing from the released data remain possible.

\paragraph{Which roles were visible?}
In the full comparison, B was visible at baseline for 70.64\% and 74.64\% of continuing choices in I and IV. In this subset, the gap was 2.524 points [2.090, 2.972]. Of 341,153 ties with B answering others, 1,038 had only F replying within the pair (0.840\% versus 0.074\% of continuing choices, gap 0.765 [0.588, 0.951]).

We also required B to answer others and F both to hear from someone besides B and to answer someone besides B. This retained 178,297 initial ties (17.391\% and 18.084\% of initial weight). B returned on 2,824 of these ties. The weighted conditional gap was 4.441 points [3.629, 5.220].

\paragraph{Support in resampling.}
For each of 2,000 forum draws, we summed the original weights $w_s$ in Equation~\ref{eq:weights} over strata still represented in every group and divided by the original sum. This measures coverage of the original target. The estimates themselves rebuild weights in each draw.

\begin{table}[!htbp]
\centering
\caption{Coverage of the original target across draws and under a minimum number of forums}
\label{tab:coverage}
\small
\renewcommand{\arraystretch}{1.14}
\begin{tabular*}{\linewidth}{@{\extracolsep{\fill}}lrrrrr@{}}
\toprule
& \multicolumn{3}{c}{Whole-forum resamples} & \multicolumn{2}{c}{Six or more forums}\\
\cmidrule(lr){2-4}\cmidrule(lr){5-6}
Comparison & Original strata & Median strata & Weight \% [central 95\%] & Strata & Weight \%\\
\midrule
Table~\ref{tab:person} & 221 & 208 & 99.84 [99.74, 99.91] & 171 & 98.89\\
A paused or continued & 215 & 198 & 99.78 [99.67, 99.87] & 167 & 98.72\\
Also align baseline & 1,483 & 838 & 72.38 [69.44, 75.25] & 47 & 10.06\\
Split continuing A & 113 & 83 & 90.86 [87.70, 93.72] & 25 & 58.05\\
\bottomrule
\end{tabular*}
\par\smallskip
\parbox{\linewidth}{\small\emph{Note.} Coverage is the median and central range of retained weight across draws. The last columns restrict original strata to those with six distinct forums or more in every group. The four rows require four, eight, eight and twelve groups.}
\end{table}

With the six-forum rule, the continuation gap was $-4.155$ [$-6.006$, $-1.939$] and the return gap in Table~\ref{tab:person} was 2.216 points [1.840, 2.606]. For A paused versus continuing, the difference in gaps was $-0.172$ [$-0.673$, 0.330]. Also aligning baseline left only 5,606 pause and 9,404 continuing encounters (difference $-0.410$ [$-3.088$, 2.330]). With continuing A split instead, the gap was 3.638 [0.472, 6.993] points larger when A also answered F. With six forums per group in a stratum, the chance that a draw misses at least one group is at most $12\exp(-6)$ across twelve groups. We rebuild weights and drop any unsupported strata within this smaller set. The last two comparisons now describe much smaller populations.

\clearpage
\subsection{Which part of the member's list changed?}
\label{app:lists}
\paragraph{Counting lists and counting replies.}
Table~\ref{tab:listdetail} gives the four groups behind Figures~\ref{fig:conditions} and~\ref{fig:destinations}. Only the middle block requires a reply to F.

\begin{table}[!htbp]
\centering
\caption{Receipt, turnover and return, by forum size}
\label{tab:listdetail}
\small
\renewcommand{\arraystretch}{1.12}
\setlength{\tabcolsep}{2.5pt}
\begin{tabular*}{\linewidth}{@{\extracolsep{\fill}}lrrrr@{}}
\toprule
Outcome & I & II & III & IV\\
\midrule
\multicolumn{5}{@{}l}{\emph{All initial lists, any responder on the first list}}\\
Any reply & 41.47 [40.41, 42.55] & 40.50 [39.44, 41.62] & 41.91 [40.99, 42.83] & 42.02 [40.89, 43.04]\\
\quad Standardized & 42.20 [41.10, 43.14] & 40.44 [39.43, 41.40] & 40.70 [39.87, 41.44] & 38.14 [37.29, 38.86]\\
All names changed & 37.83 [36.86, 38.84] & 37.79 [36.81, 38.87] & 39.61 [38.79, 40.42] & 41.20 [40.01, 42.24]\\
\quad Standardized & 38.17 [37.19, 39.11] & 37.77 [36.81, 38.69] & 38.76 [37.98, 39.47] & 37.60 [36.74, 38.33]\\
Previous name present & 3.64 [3.23, 4.03] & 2.71 [2.39, 3.01] & 2.31 [2.07, 2.54] & 0.83 [0.69, 1.00]\\
\quad Standardized & 4.02 [3.60, 4.41] & 2.66 [2.37, 2.94] & 1.94 [1.75, 2.13] & 0.54 [0.45, 0.66]\\
\addlinespace[4pt]
\multicolumn{5}{@{}l}{\emph{Among lists with a further reply}}\\
All names changed & 91.23 [90.34, 92.17] & 93.32 [92.61, 94.03] & 94.50 [93.99, 95.02] & 98.03 [97.60, 98.37]\\
\quad Standardized & 90.47 [89.55, 91.43] & 93.41 [92.73, 94.10] & 95.23 [94.81, 95.68] & 98.58 [98.26, 98.82]\\
\addlinespace[4pt]
\multicolumn{5}{@{}l}{\emph{All initial lists, outside responders only}}\\
At least one continued & 58.17 [56.67, 59.65] & 61.55 [59.86, 63.23] & 64.88 [63.27, 66.49] & 73.34 [70.80, 75.48]\\
\quad Standardized & 60.79 [59.44, 61.91] & 61.07 [59.79, 62.34] & 60.97 [59.76, 62.09] & 64.38 [62.40, 65.98]\\
At least one returned & 3.16 [2.79, 3.54] & 2.41 [2.12, 2.70] & 2.09 [1.87, 2.32] & 0.79 [0.66, 0.96]\\
\quad Standardized & 3.53 [3.14, 3.90] & 2.37 [2.10, 2.64] & 1.75 [1.58, 1.92] & 0.52 [0.43, 0.63]\\
\bottomrule
\end{tabular*}
\par\smallskip
\parbox{\linewidth}{\small\emph{Note.} The first line of each pair is unadjusted (211,411 initial lists, 88,511 with a further reply). The indented line uses Equation~\ref{eq:weights} (209,993 initial lists, 87,864 with a further reply). Cells are percentages with pointwise 95\% intervals from 2,000 forum draws. An outside responder can return by answering F alone.}
\end{table}

\paragraph{Who was on the second list?}
Of 93,085 first lists with a single responder, 62,804 had no reply to F in the next period, 30,024 changed completely and 257 had a return. For 118,326 lists with several names the corresponding counts were 60,096, 55,668 and 2,562. In total these outcomes accounted for 58.13\%, 40.53\% and 1.33\% of initial lists.

Of 2,819 lists with a return, 2,597 included a returning outside writer (92.12\%) and 222 did not. A person absent from the first list also replied in 2,268 of the 2,597 and 200 of the 222. That leaves 351 lists made up entirely of earlier responders. A could reappear as one of the new names.

\paragraph{When only B replied initially.}
Of 47,091 cases where B answered others, F heard back in 16,407. In 37 of those F replied to B but B did not reply to F. Among the remaining 45,994 cases, F heard back in 13,874 and went unanswered in 32,120. In 37 of those 13,874, F was B's sole addressee. In total 30,281 second lists were nonempty.

\paragraph{B on lists of similar length.}
Among continuing choices where F heard back (Table~\ref{tab:lengthB}), the gap in the probability that B appeared on the list, in points for I minus IV, was 1.71 [0.92, 2.56] for one responder, 4.43 [3.20, 5.82] for two or three, 7.10 [5.53, 8.84] for four to seven, and 14.12 [10.60, 17.84] for eight or more.

\paragraph{When several names narrowed to B alone.}
For the 249 outside returns in Figure~\ref{fig:contract}, 129 addressed fewer other people, 24 the same number and 96 more. Counts reaching at least eight others both times were 56, 3 and 56, respectively. This gives 115 who maintained a wide reach (46.18\%) and 134 who did not.

\paragraph{Who supplied the later gap?}
Pairs without an early return contributed 2.694 points (Appendix~\ref{app:windows}). The 735 later returns with F hearing from others early accounted for 1.923 [1.408, 2.514], the 160 with F unanswered for 0.771 [0.483, 1.074]. Each group uses all fixed pairs with their original shares.
\par Holding each pair's observed early outcome fixed and redrawing only later lists gave 1.683 points for later-only returns and 0.328 for double returns. Observed contributions exceeded these by 1.011 [0.484, 1.602] and 0.393 [0.177, 0.627]. When we redraw both windows independently, each pair can change its early status too. This splits the same 2.011 points into 1.806 and 0.205. Later-only pairs supplied 78.87\% of the observed gap against 83.68\% and 89.79\% expected. Differences were $-4.81$ points [$-10.63$, 0.42] and $-10.91$ [$-18.56$, $-4.01$]. Both denominators stayed positive in all 2,000 resamples.

\end{document}